\PassOptionsToPackage{usenames,dvipsnames}{xcolor}
\documentclass{jfmc}

\usepackage{xcolor}
\usepackage{amsmath}
\usepackage{amssymb}
\usepackage{booktabs}
\usepackage{graphicx}
\usepackage{orcidlink}
\usepackage{multirow}
\usepackage{subcaption}
\usepackage{array}
\usepackage{adjustbox}
\usepackage{hyperref}
\hypersetup{colorlinks=true,allcolors=blue}

\usepackage{cleveref}
\crefformat{section}{\S#2#1#3}
\crefformat{subsection}{\S#2#1#3}
\crefformat{subsubsection}{\S#2#1#3}

\graphicspath{{./}{figures/}}

\shorttitle{An equivariant hydrodynamic force model for Euler--Lagrange simulations}
\shortauthor{H. Elmestikawy et al.}

\title{An equivariant
hydrodynamic force model for volume-filtered
Euler--Lagrange point-particle simulations}

\author{Hani Elmestikawy\aff{1}~\orcidlink{0000-0003-0083-2360},
Akshay Chandran\aff{1}~\orcidlink{0000-0002-2273-5601},
Lowkya Kandari\aff{1}~\orcidlink{0009-0006-5603-966X},
Max Hausmann\aff{1}~\orcidlink{0000-0002-4342-4749},
Bruno Blais\aff{2}~\orcidlink{0000-0001-6053-6542}
\and Berend van Wachem\aff{1}\corresp{\email{berend.van.wachem@multiflow.org}}~\orcidlink{0000-0002-5399-4075}}

\affiliation{\aff{1}Chair of Mechanical Process Engineering, Otto-von-Guericke-Universität Magdeburg, 39106 Magdeburg, Germany
\aff{2}CHAOS laboratory, Department of Chemical Engineering, Polytechnique Montréal, Montréal H3T 1J4, Canada}

\begin{document}
\maketitle

\begin{abstract}
Predicting the hydrodynamic forces on particles in flows remains a fundamental challenge in point-particle simulations. In this paper, we propose a hydrodynamic force closure that predicts the hydrodynamic forces on individual particles based only on local volume-filtered quantities. The model combines a physically motivated scalar force scaling and an equivariant neural network.
This preserves rotational and reflection symmetries by construction and recovers the drag limit of an isolated particle. 
Information on the flow structures and the particle arrangement around each particle is incorporated through spatial derivatives of the filtered fluid velocity and solid volume fraction fields. The neighboring particles enter the model only through these fields, so that the number of model inputs is independent of the number of neighboring particles and no restrictive assumption of pairwise interactions is made.
The model is trained and assessed using particle-resolved direct numerical simulations of monodisperse assemblies of spherical particles, for Reynolds numbers ranging from 0.1 to 300, solid volume fractions ranging from 0.01 to 0.6, and filter widths ranging from 0.5 to 5 particle diameters.
An a priori assessment demonstrates that the model captures approximately 86\% of the variance of the normalized drag forces and 68\% of the variance of the normalized lift forces, and that it retains its predictive capability, even for large filter widths. The results show that the local relative fluid velocity and the solid volume fraction, on which most existing hydrodynamic force models are based, do not provide a sufficient description of the interactions between the fluid and the individual particles. A substantial part of the particle-to-particle variation of the hydrodynamic forces, which is commonly considered to be lost by volume filtering, can, in fact, be recovered from the additional physical information contained in the volume-filtered fields.
\end{abstract}

\section{Introduction}
\label{sec:intro}

Accurate modeling of particle-laden flows remains an ongoing challenge. Despite the sustained efforts put into analyzing these flows, the increase in computational resources, and the plethora of simulation frameworks, a complete understanding is still unattainable \citep{Brandt2022}. The complexity inherent to particle-laden flows primarily stems from the interaction and exchange occurring between the continuous and dispersed phases which spans a large spectrum of scales. Since resolving all the relevant length and time scales is computationally infeasible for systems of practical relevance, numerical simulations of such systems must rely on coarse-grained methods and/or reduced order models \citep{Subramaniam2013}.

High-fidelity methods such as particle-resolved direct numerical simulations (PR-DNS) offer an almost model-free framework for solving the Navier-Stokes equations while resolving the particles; however, this comes at the expense of very high computational costs. These methods can still provide invaluable insight into understanding the underlying physics in limited small-scale configurations ($10^3$ to $10^4$ particles) \citep{Maxey2017,Schneiders2017a}. To bridge the gap to industrial-scale flows ($10^6$ particles or more), Euler-Lagrange (EL) point particle methods treat the dispersed phase as point particles that are tracked in Lagrangian fashion, while the carrier fluid phase is solved on an Eulerian grid. By circumventing the constraint of resolving the particle geometry, the detailed pressure and shear stress distributions across particle surfaces are no longer directly accessible, making closures necessary to account for the momentum exchange between the particles and the fluid. Based on the volume fraction and density ratio, this momentum exchange can be modeled either via one-way, two-way or even four-way coupling \citep{Elghobashi1994, Kuerten2016}. Regardless of the degree of coupling, hydrodynamic forces acting on particles remain essential for predictive particle tracking. 

For a mathematically rigorous description in EL frameworks, spatial volume-filtering approaches directly filter the governing Navier--Stokes equations using a smoothing kernel defined by a characteristic length scale, typically larger than the particle size \citep{Anderson1967}. By projecting interphase forces onto the fluid phase through a smooth kernel rather than treating them as singular point sources, this filtered formulation circumvents the inherent mesh dependency of the standard particle-source-in-cell (PSIC) methods \citep{Capecelatro2013, Hausmann2024a}. 
Drag laws for an isolated particle, such as that of \cite{Schiller1933}, are formulated in terms of the undisturbed fluid velocity, i.e. the fluid velocity that would exist at the particle position if this particle were absent. In a two-way coupled simulation, however, the fluid velocity available at the particle position contains the disturbance induced by the momentum source of the particle itself, so that the slip velocity, and with it the drag force, is underestimated when the particle size is not small compared with the mesh spacing or filter width~\citep{Hausmann2024a}. Several procedures have been proposed to recover the undisturbed velocity from the disturbed fluid velocity field~\citep{Balachandar2022,Evrard2020a,Chandran2025a}, whereas \cite{vanWachem2025} have formulated the drag force directly as a function of the volume-filtered fluid velocity, so that no recovery of the undisturbed velocity is required.

The force model nevertheless remains critical to closing the volume-filtered equations, and a wide spectrum of closures has been proposed in the literature. Early models, such as that of \cite{Schiller1933},
consider only the drag of an isolated particle and lack accuracy in complex or dense suspensions.
To capture multi-particle effects, subsequent drag correlations consider particle assemblies to predict average drag force \citep{Tang2015, Tenneti2011}; while these mark a major improvement, two key limitations remain. First, these models are typically derived from PR-DNS, using average measures for velocity and volume fraction and are not directly suited to process local volume-filtered inputs. Second, by predicting only an ensemble-averaged drag force, they lack the ability to capture particle-to-particle force variations that can be significant \citep{Akiki2016a}.

In our previous work \citep{vanWachem2025}, the focus was on formulating closures explicitly designed to take volume-filtered inputs, which are readily available within EL frameworks. A drag correlation was developed---similar to the expression proposed by \citet{Tenneti2011}---that incorporates local volume-filtered fields. While this approach successfully predicted the mean drag force, its explicit algebraic structure proved too rigid to capture significant particle-to-particle force variations, and no attempt was made to model lift. This demonstrated that while volume-filtered inputs contain essential local information, mapping these variables to a reliable, particle-resolved force estimation requires a more flexible function approximator---naturally motivating a machine learning (ML) closure.

Over the past decade, multiple attempts to use ML for force closures of monodisperse assemblies of particles have been made \citep{Seyed-Ahmadi2022, Siddani2023, Reuter2023, Jbara2025}. These ML models typically employ neural networks trained on relative particle positions as inputs, often relying on the so-called \emph{pairwise interaction} baked into the network architecture. Under the pairwise assumption \citep{Akiki2017a}, the net force acting on a particle is modeled as a linear superposition of force perturbations governed by binary interactions between neighbor particles. Although this approach captures pairwise wake effects to some extent, it exhibits clear physical and implementation limitations. Physically, linear superposition of pairwise perturbations neglects higher-order multi-particle interactions, where multiple particles alter the local flow field beyond simple binary additions. 
From an implementation standpoint, deploying these models in an EL simulation requires the positions of all neighboring particles within a search radius, and a force contribution is evaluated for each pair of particles, so that the computational cost of the force model increases with the number of neighboring particles.

In this work, we present a data-driven ML closure formulated on local volume-filtered fields to accurately capture particle-to-particle force variations in monodisperse assemblies. To ensure physical consistency, the network architecture explicitly embeds frame equivariance under spatial rotations and reflections through its building blocks. Additionally, known asymptotic physical limits, such as the single-particle drag limit, are captured through targeted data augmentation. 
By mapping these volume-filtered fields directly to force variations, this approach accounts for complex multi-particle interactions without taking the positions of the neighboring particles as model inputs. The neighboring particles enter the model only through the local particle volume fraction and its spatial derivatives, which are evaluated from the particles within a distance of approximately $2d_\mathrm{p}$, so that the number of model inputs is independent of the number of neighboring particles and the required search radius is known a priori.
Finally, the performance, accuracy, and generalization of the proposed model are systematically evaluated against high-fidelity PR-DNS datasets across a wide range of Reynolds numbers and solid volume fractions.

The rest of the paper is structured as follows: Section~\ref{sec:method} details the governing equations for volume-filtered particle-laden flows. The PR-DNS setup and the extraction of the volume-filtered quantities are described in Section~\ref{sec:data_acquisition}. Next, Section~\ref{sec:force_model_formulation} outlines the construction of the hydrodynamic force model, including the force decomposition, scaling factor, and necessary equivariance properties. Then, Section~\ref{sec:ml_framework} provides information on the structure of the equivariant neural network and its training details. The \textit{a priori} predictive capability of the neural network, along with an analysis of the relative significance of the input features, is detailed in Section~\ref{sec:results}. Afterwards, Section~\ref{sec:guidelines} offers practical guidelines for implementing the trained neural network within existing point-particle simulation frameworks. Finally, Section~\ref{sec:conclusion} highlights the main findings of the work.

\section{Modeling of particle-laden flows}
\label{sec:method}
\subsection{Governing equations}
\label{sec:governing_eqns}
In this section, the equations that govern the motion of a particle-laden flow are briefly reviewed. The translational velocity $\boldsymbol{v}_{\mathrm{p},q}$ of the rigid particle with the index $q$ is given by Newton's second law
\begin{align}
   \rho_\mathrm{p}V_\mathrm{p}\dfrac{\mathrm{d}\boldsymbol{v}_{\mathrm{p},q}}{\mathrm{d}t} = \boldsymbol{F},
\end{align}
and the position of the center of mass, $\boldsymbol{x}_{\mathrm{p},q}$, is given as
\begin{align}
    \dfrac{\mathrm{d}\boldsymbol{x}_{\mathrm{p},q}}{\mathrm{d}t}=\boldsymbol{v}_{\mathrm{p},q},
\end{align}
where $\rho_\mathrm{p}$ is the density of the particle, $V_\mathrm{p}$ is its volume, and $\boldsymbol{F}$ is the sum of all forces acting on the particle. This article is particularly concerned with the hydrodynamic force, $\boldsymbol{F}_\mathrm{h}$, but $\boldsymbol{F}$ can also include other external forces such as collision forces or gravity. \\
The governing equations for the fluid are widely accepted to be the Navier-Stokes equations (NSE) with no-slip boundary conditions applied at the particle surfaces. However, resolving the particle geometry and small-scale near-surface flow structures is computationally prohibitive for large numbers of particles; consequently, simulations of such systems typically rely on the solution from a statistical measure of a subset of all possible realizations or the spatially low-pass filtered flow field. In the present article, the latter approach is employed. More precisely, it is solved for the volume-filtered flow field. Volume-filtering is a generalization of spatial filtering to discontinuous flow domains proposed by \citet{Anderson1967} and defined as
\begin{align}
\label{eq:volumefiltering}
\varepsilon_{\textrm{f}}(\boldsymbol{x}) \overline{\varPhi}(\boldsymbol{x}) = \int_{\Omega_\mathrm{f}} \varPhi(\boldsymbol{y}) g(|\boldsymbol{x} - \boldsymbol{y}|) \mathrm{d} V_y,
\end{align}
where $\varPhi$ is a generic flow quantity, $g$ is the filter kernel with an associated filter width $\sigma$, $\Omega_\mathrm{f}$ is the domain occupied by fluid, and $\varepsilon_\mathrm{f}$ is the fluid volume fraction and defined as
\begin{align}
\varepsilon_{\textrm{f}}(\boldsymbol{x})  = \int_{\Omega_\mathrm{f}} g(|\boldsymbol{x} - \mathbf{y}|) \mathrm{d} V_y.
\end{align}
The filter kernel $g$ is assumed to be a Gaussian with a standard deviation $\sigma$ for the remainder of this article, but the concepts presented below also apply analogously to other choices of the filter kernel. \\
Applying volume-filtering to the NSE of a flow with constant density $\rho_\mathrm{f}$ and dynamic viscosity $\mu_\mathrm{f}$ gives \citep{Hausmann2024a}
\begin{align}
\frac{\partial \varepsilon_{\textrm{f}}}{\partial t} + \frac{\partial}{\partial x_i} (\varepsilon_{\textrm{f}} \bar{u}_i) &= 0, \\
\rho_{\textrm{f}} \frac{\partial \varepsilon_{\textrm{f}} \bar{u}_i}{\partial t} + \rho_{\textrm{f}} \frac{\partial}{\partial x_j} (\varepsilon_{\textrm{f}} \overline{u_i  u_j}) &= -\frac{\partial \varepsilon_{\textrm{f}} \bar{p}}{\partial x_i} + \mu_{\textrm{f}} \frac{\partial^2 \varepsilon_{\textrm{f}} \bar{u}_i}{\partial x_j \partial x_j} - s_{i} + \mu_{\textrm{f}} \mathcal{E}_i,
\end{align}
where $u_i$ is the fluid velocity and $p$ is the pressure. Note that these volume-filtered NSE are exact (solving the volume-filtered NSE gives the same result as solving the NSE and subsequently volume-filtering), but not closed, since some terms require knowledge of unfiltered quantities. These unclosed terms are the filtered advection term (second term on the left hand side), the viscous closure $\mathcal{E}_i$ that has been shown to have an analytical closed form expression for translational motion of spherical particles \citep{Hausmann2024a}, and the particle momentum source that is defined as
\begin{equation*}
s_i = \sum_{q} \int_{\partial \Omega_{\mathrm{p},q}} g(|\boldsymbol{x} - \mathbf{y}|) \left[ -p \delta_{ij} + \mu_{\textrm{f}} \left( \frac{\partial u_i}{\partial y_j} + \frac{\partial u_j}{\partial y_i} \right) \right] n_j \mathrm{d} A_y,
\end{equation*}
where $\Omega_{\mathrm{p},q}$ is the domain occupied by particle with the index $q$ and $\boldsymbol{n}$ is the surface normal vector pointing into the fluid. The particle momentum source is of particular interest for the present article as it is closely related to the hydrodynamic force. The lowest order approximation of the particle momentum source is given as \citep{Jackson1997}
\begin{align}
    s_i \approx \sum_q g(|\boldsymbol{x} - \boldsymbol{x}_{\mathrm{p},q}|) F_{\mathrm{h},q,i},
\end{align}
which has been empirically confirmed to be accurate for some simple cases for $\sigma>d_\mathrm{p}$, where $d_\mathrm{p}$ is the particle diameter \citep{Hausmann2024a}. Therefore, a reliable expression for the hydrodynamic force contributes to closing the momentum exchange between fluid and particles. 

\section{Data acquisition}
\label{sec:data_acquisition}
\subsection{PR-DNS of dense suspensions}
\label{sec:prdns_setup}
To generate high-fidelity training and validation data, PR-DNS is performed on assemblies of monodisperse spherical particles randomly positioned in a periodic cubic domain. The simulations are conducted using the finite-volume flow solver developed by \citet{Denner2020}, which solves the incompressible NSE through second-order accurate spatial and temporal discretizations. To satisfy the no-slip and no-penetration boundary conditions at the particle surface, an immersed boundary method (IBM) based on the work of \citet{AbdolAzis2019} is incorporated. The fluid mesh is adaptively refined in the proximity of the particle surfaces to maintain a particle diameter to cell size ratio of $d_\mathrm{p}/\Delta x \approx 32$. The flow is driven by a constant body force and is evolved until reaching a stationary state.

The aforementioned numerical framework is employed to generate a comprehensive dataset covering various global solid volume fractions $\langle\varepsilon_\mathrm{p}\rangle$ and superficial particle Reynolds numbers $\mathrm{Re}_s$ ranging from $0.1$ up to approximately $300$.
$\mathrm{Re}_s$ is defined based on the superficial velocity, such that:
\begin{equation}
    \mathrm{Re}_s = \frac{\rho_\mathrm{f} u_s d_\mathrm{p}}{\mu_\mathrm{f}}, 
\end{equation}
where the superficial velocity, $u_s$, is defined as:
\begin{equation}
    u_s = \frac{1}{V_\mathrm{total}} \int_{\Omega_\mathrm{f}} u_{x}(\boldsymbol{x}) \, \mathrm{d}V.
\end{equation}
Here, $V_\mathrm{total}$ denotes the total volume occupied by both fluid and particles, and $u_{x}$ represents the fluid velocity component in the direction of the driving source term. In this work, the PR-DNS dataset builds upon the existing dataset of \citet{vanwachem2024} (available via \citet{vanwachem2023}) spanning $0.1 \leq \mathrm{Re}_s \leq 300$ and $0.1 \leq \langle \varepsilon_\mathrm{p} \rangle \leq 0.6$, which is extended in this study to include two additional dilute configurations at $\langle\varepsilon_\mathrm{p}\rangle = 0.01$ and $0.05$ in an effort to better capture the transition to the single-particle asymptotic limit. For each $(\mathrm{Re}_s, \langle\varepsilon_\mathrm{p}\rangle)$ pair, $3$ independent realizations of random assemblies containing $102\text{--}159$ particles are simulated, yielding a total of $19{,}050$ data points across the $\mathrm{Re}_s$, $\langle\varepsilon_\mathrm{p}\rangle$ parameter space where the volume-filtered hydrodynamic quantities are measured.

\subsection{Extraction of volume-filtered quantities}
\label{sec:data_extraction}
The goal is to derive a model that predicts the hydrodynamic force on each individual particle from quantities that are available in a point-particle simulation that relies on the volume-filtering framework. The output of the aspired model, i.e., the hydrodynamic force on each particle, is directly available from the PR-DNS. However, the inputs, i.e., volume-filtered flow quantities, are not part of the PR-DNS solution that solves for the unfiltered flow field and requires additional processing. \\
The input quantities can be divided into three different categories: (\romannumeral 1) quantities derived from the volume-filtered velocity field, such as the filtered velocity at the particle position and its spatial derivatives, that possess information on the flow regime, (\romannumeral 2) the volume fraction at the particle position and its spatial derivatives that possess information on the local structure of the particle arrangement, and (\romannumeral 3) the filter width itself. In this work, all volume-filtered quantities are generated using a Gaussian filtering kernel $g(\boldsymbol{r})$, defined as:
\begin{align}
g(\boldsymbol{r}) = \frac{1}{(2\pi\sigma^2)^{3/2}} \exp\left( -\frac{\|\boldsymbol{r}\|^2}{2\sigma^2} \right),
\label{eq:filter_kernel}
\end{align}
where $\sigma$ represents the filter width, which is crucial for interpreting quantities in categories (\romannumeral 1) and (\romannumeral 2) since filtered fields can vary significantly across different $\sigma$.\\

\noindent\textbf{\textit{Category (\romannumeral 1), Filtered velocity and its gradients:}}
Quantities belonging to category (\romannumeral 1) are obtained by explicit volume-filtering of the PR-DNS flow fields with different filter widths according to Eq.~\eqref{eq:volumefiltering}. To obtain the volume-filtered velocity field, it is exploited that the simulation domains are periodic and that a convolution simplifies to a multiplication in Fourier space. Therefore, the volume-filtered velocity field is obtained as
\begin{align}
    \varepsilon_\mathrm{f}\overline{u}_i = \mathcal{F}^{-1}\{ \mathcal{F}\{I_\mathrm{f}u_i\} \mathcal{F}\{g\} \},
\end{align}
where $\mathcal{F}$ indicates the Fourier transform operator and $I_\mathrm{f}$ is the fluid indicator function that is defined as
\begin{align}
    I_\mathrm{f}(\boldsymbol{x}) = \begin{cases}
  1 & \text{if } \boldsymbol{x} \in \Omega_\mathrm{f} \\
  0 & \text{otherwise}.
\end{cases}
\end{align}
The resulting inputs are the volume-filtered velocity, $\varepsilon_\mathrm{f}\overline{u}_i$, and its gradient, $\partial \varepsilon_\mathrm{f}\overline{u}_i/\partial x_j$, trilinearly interpolated at the respective particle center. In the corresponding point-particle simulation, both quantities are obtained by interpolation to the particle center in the particle frame of reference. That means,  $\varepsilon_\mathrm{f} v_{\mathrm{p},i}$ and $v_{\mathrm{p},i} \partial \varepsilon_\mathrm{f}/\partial x_j$ must be subtracted from the filtered fluid velocity and its gradient, respectively. Accordingly, we define the relative filtered velocity vector, $\boldsymbol{u}_\mathrm{r}$, and the relative filtered velocity gradient tensor, $\mathbf{J}$, evaluated at the particle center as
\begin{equation}
    \boldsymbol{u}_\mathrm{r} = \varepsilon_\mathrm{f}\overline{\boldsymbol{u}}_\mathrm{f} - \varepsilon_\mathrm{f}\boldsymbol{v}_\mathrm{p}, \qquad \mathbf{J} = \nabla(\varepsilon_\mathrm{f}\overline{\boldsymbol{u}}_\mathrm{f}) - \boldsymbol{v}_\mathrm{p} \otimes \nabla\varepsilon_\mathrm{f} = \nabla \boldsymbol{u}_\mathrm{r},
    \label{eq:rel_vel_and_grad}
\end{equation}
where $\boldsymbol{v}_\mathrm{p}$ is spatially uniform for a given particle, so $\nabla(\varepsilon_\mathrm{f}\boldsymbol{v}_\mathrm{p}) = \boldsymbol{v}_\mathrm{p} \otimes \nabla\varepsilon_\mathrm{f}$. For the stationary particle assemblies in our PR-DNS dataset, $\boldsymbol{v}_\mathrm{p} = \boldsymbol{0}$, and these quantities reduce to $\boldsymbol{u}_\mathrm{r} = \varepsilon_\mathrm{f}\overline{\boldsymbol{u}}_\mathrm{f}$ and $\mathbf{J} = \nabla(\varepsilon_\mathrm{f}\overline{\boldsymbol{u}}_\mathrm{f})$; however, the model is formulated in terms of $\boldsymbol{u}_\mathrm{r}$ and $\mathbf{J}$ to ensure Galilean invariance. It is important to realize that the filter width is determined by the point-particle simulation and influenced by the validity of the available closure models and the available computational resources. More in depth discussions on the choice of the filter width in point-particle simulations may be found in \citet{Hausmann2024a,Hausmann2026b}. The PR-DNS are volume-filtered for filter widths in the range $\sigma/d_\mathrm{p}=[0.5,1,2,3,4,5]$, 
covering the majority of filter widths that are common for point-particle simulations. \\

\noindent\textbf{\textit{Category (\romannumeral 2), Volume fraction and its spatial derivatives:}}
Although these quantities can in principle be extracted directly from the explicitly filtered PR-DNS indicator fields, they can also be computed analytically for spherical particles since the filter kernel is a Gaussian. We adopt the latter approach to obtain exact evaluations at arbitrary particle positions. While the filter width in point-particle simulations is typically constrained by grid resolution and closure validity~\citep{Hausmann2024a}, computing the volume fraction and its derivatives analytically allows for greater flexibility, making it independent of the specific filter width chosen in the point-particle simulation.\\
The particle volume fraction field due to the presence of one particle, $\varepsilon_{\mathrm{p}}^{*}(\boldsymbol{x})$, can be determined analytically by a convolution product of the spherical particle indicator function and the Gaussian kernel~\citep{Ireland2017, Balachandar2022}. The overall particle volume fraction field, $\varepsilon_{\mathrm{p}}(\boldsymbol{x})$, is then evaluated by superposition of particle volume fraction fields of all $N_\mathrm{p}$ particles in the domain:
\begin{align}
\varepsilon_{\mathrm{p}}(\boldsymbol{x}) &= \sum_{q=1}^{N_\mathrm{p}} \varepsilon_{\mathrm{p}}^{*}(\boldsymbol{x} - \boldsymbol{x}_{\mathrm{p},q}) \nonumber\\
 &= \sum_{q=1}^{N_\mathrm{p}} \left[ \frac{\mathrm{erf}(A_q) - \mathrm{erf}(B_q)}{2} + \frac{\exp(-A_q^2) - \exp(-B_q^2)}{\sqrt{\pi}(A_q + B_q)} \right],
 \label{eq:filtered_vf_particle}
\end{align}
where $\boldsymbol{x}_{\mathrm{p},q}$ is the location of the $q$-th particle center and $A_q$ and $B_q$ are dimensionless distance parameters defined as:
\begin{equation}
    A_q = \frac{2 \lVert \boldsymbol{x} - \boldsymbol{x}_{\mathrm{p},q}\rVert + d_\mathrm{p}}{2\sqrt{2}\sigma}, \quad B_q = \frac{2 \lVert \boldsymbol{x} - \boldsymbol{x}_{\mathrm{p},q} \rVert - d_\mathrm{p}}{2\sqrt{2}\sigma}.
\end{equation}
{For a given particle $m$, the $q = m$ term in Eq.~\ref{eq:filtered_vf_particle} represents the particle's own self-contribution, which carries no information about the surrounding particle arrangement, and depends only on $\sigma/d_\mathrm{p}$ when evaluated at $\boldsymbol{x} = \boldsymbol{x}_{\mathrm{p},m}$. Subtracting this self-contribution term defines the particle volume fraction deviation field from the perspective of particle $m$,
\begin{equation}
\delta_{\varepsilon,m}(\boldsymbol{x}) = \varepsilon_{\mathrm{p}}(\boldsymbol{x}) - \varepsilon_{\mathrm{p}}^{*}(\boldsymbol{x} - \boldsymbol{x}_{\mathrm{p},m}) = \sum_{\substack{q=1 \\ q \neq m}}^{N_\mathrm{p}} \varepsilon_{\mathrm{p}}^{*}(\boldsymbol{x} - \boldsymbol{x}_{\mathrm{p},q}).
\label{eq:delta_epsilon_field}
\end{equation}
Building upon Eq.~\ref{eq:delta_epsilon_field}, the corresponding gradient, $\partial \delta_{\varepsilon,m} / \partial x_i$, and Hessian, $\partial^2 \delta_{\varepsilon,m} / \partial x_i \partial x_j$, evaluated at the particle center $\boldsymbol{x} = \boldsymbol{x}_{\mathrm{p},m}$ can be derived analytically as given in Eqs.~\ref{eq:vf_gradient} and~\ref{eq:vf_hessian} in Appendix~\ref{sec:vf_gradients}. Excluding the self-contribution term ensures that $\delta_{\varepsilon,m}$ and its spatial derivatives vanish for an isolated particle; while the self-gradient of $\varepsilon_{\mathrm{p}}^{*}$ vanishes at $\boldsymbol{x} = \boldsymbol{x}_{\mathrm{p},m}$, its self-Hessian approaches a non-zero constant isotropic tensor (Eq.~\ref{eq:vf_hessian_zerolimit}). Consequently, these volume fraction deviation quantities can be evaluated analytically at any filter width, independent of the choice made in the point-particle simulation.}

\begin{figure}
    \centering
    \includegraphics[width=0.58\textwidth]{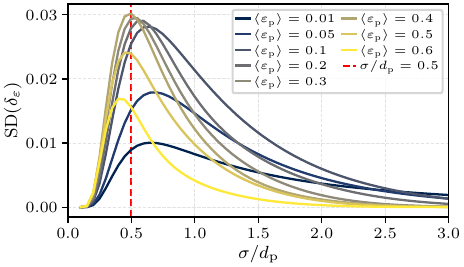}
    \caption{Standard deviation of $\delta_\varepsilon$ evaluated at the particle centers, $\mathrm{SD}(\delta_\varepsilon)$, as a function of $\sigma / d_\mathrm{p}$ for different global solid volume fractions $\langle\varepsilon_\mathrm{p}\rangle$. The vertical dashed red line marks the chosen filter scale $\sigma / d_\mathrm{p} = 0.5$.}
    \label{fig:vfrac_std}
\end{figure}

\begin{figure}
    \centering
    \includegraphics[width=\textwidth]{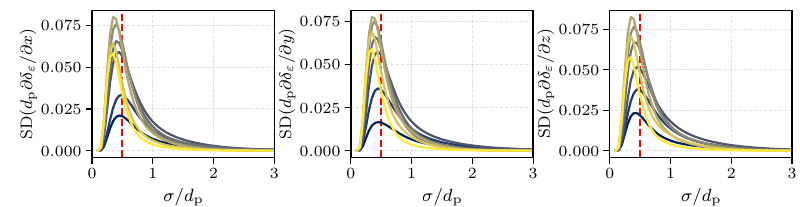}
    \caption{Standard deviation of the normalized gradient of $\delta_\varepsilon$ evaluated at the particle centers, $\mathrm{SD}(d_\mathrm{p} \partial \delta_\varepsilon / \partial x_i)$, as a function of $\sigma / d_\mathrm{p}$ for different $\langle\varepsilon_\mathrm{p}\rangle$ (same color coding as in Fig.~\ref{fig:vfrac_std}), showing the $x$-, $y$-, and $z$-components from left to right. The vertical dashed red line marks $\sigma / d_\mathrm{p} = 0.5$.}
    \label{fig:grad_std}
\end{figure}

\begin{figure}
    \centering
    \includegraphics[width=\textwidth]{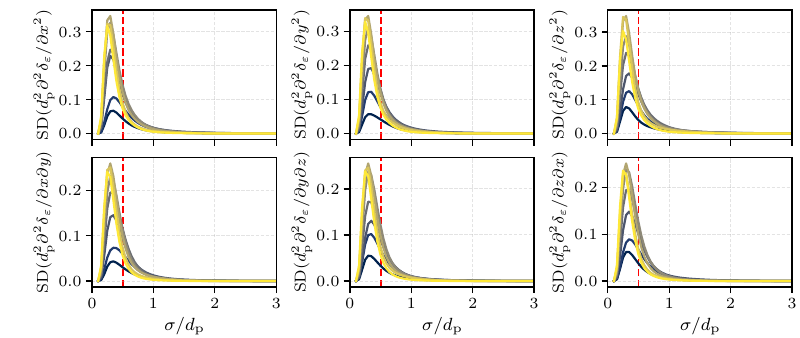}
    \caption{Standard deviation of the normalized Hessian components of $\delta_\varepsilon$ evaluated at the particle centers, $\mathrm{SD}(d_\mathrm{p}^2 \partial^2 \delta_\varepsilon / \partial x_i \partial x_j)$, as a function of $\sigma / d_\mathrm{p}$ for different $\langle\varepsilon_\mathrm{p}\rangle$ (same color coding as in Fig.~\ref{fig:vfrac_std}), showing the diagonal components ($xx$, $yy$, $zz$) in the top row and off-diagonal components ($xy$, $yz$, $zx$) in the bottom row from left to right. The vertical dashed red line marks $\sigma / d_\mathrm{p} = 0.5$.}
    \label{fig:hessian_std}
\end{figure}

To assess how the choice of $\sigma/d_\mathrm{p}$ influences the information content in volume fraction deviation and its gradients, the variation of these volume-filtered quantities must be quantified across different filter scales. An excessively large $\sigma/d_\mathrm{p}$ would smooth out local structural fluctuations, reducing the feature variance available for model training. Conversely, an overly narrow filter width can miss broader structural trends. To systematically identify a suitable $\sigma/d_\mathrm{p}$, we compute the standard deviation of the volume fraction deviation, its gradient components, and its Hessian tensor components, evaluated at all the particle centers present in our dataset while varying $\sigma/d_\mathrm{p}$. Here, the gradient and Hessian components are normalized by $d_\mathrm{p}$ and $d_\mathrm{p}^2$, respectively. The resulting standard deviation as a function of $\sigma/d_\mathrm{p}$ is shown in Figs.~\ref{fig:vfrac_std}, \ref{fig:grad_std}, and \ref{fig:hessian_std} (omitting the particle index $m$ for brevity). Across the tested range, the standard deviation exhibits a distinct peak highlighting the favorable range of $\sigma/d_\mathrm{p}$. Although the precise location of the maximum variance shifts marginally depending on the global solid volume fraction and the quantity examined, $\sigma/d_\mathrm{p} = 0.5$ provides a good trade-off. Based on this trend, volume fraction deviation and its higher-order gradients evaluated at $\sigma/d_\mathrm{p} = 0.5$ (highlighted with the dashed red lines in the figures) are chosen as input features to our model. 

\section{Hydrodynamic force model formulation}
\label{sec:force_model_formulation}

In this section, we present the mathematical structure of the hydrodynamic force model. We first introduce the decomposition of the force into a scalar magnitude part and non-dimensional vector coefficients. Then, details on the scalar part are provided and how it is developed. Finally, the physical frame-indifference of the hydrodynamic force (model equivariance) is discussed.

\subsection{General model structure}
\label{subsec:general_model_structure}

In the proposed model for the full hydrodynamic force acting on an individual particle, $\boldsymbol{F}_\mathrm{h}$, the force can be expressed as a product of two terms: a magnitude scaling factor, $F_\mathrm{s}$, and a non-dimensional force vector coefficient, $\boldsymbol{H}_\mathrm{p}$:
\begin{equation}
\boldsymbol{F}_\mathrm{h} = F_\mathrm{s} \cdot \boldsymbol{H}_\mathrm{p}. 
\label{Eq:general_form}
\end{equation}

Both $F_\mathrm{s}$ and $\boldsymbol{H}_\mathrm{p}$ are modeled as functions of readily available volume-filtered quantities evaluated at the location of the particle center. By decomposing the force into these two terms, the dominant magnitude scaling is isolated in the scalar $F_\mathrm{s}$ and is closely related to the ensemble average of the drag force on an assembly of particles. The coefficient vector, $\boldsymbol{H}_\mathrm{p}$, on the other hand focuses solely on capturing the local force deviation of each individual particle from the scaling factor, along with directional variations, such as the presence of a lift component normal to the relative velocity direction.

To better understand this decomposition, it is instructive to examine how classical drag modeling fits into the proposed formulation. If one were to use traditional ensemble-averaged mean drag correlations (such as the works of \citet{Beetstra2007, Tenneti2011, Tang2015}), $F_\mathrm{s}$ would correspond to that mean drag prediction of statistically homogeneous particle arrangements, while $\boldsymbol{H}_\mathrm{p}$ would reduce to a unit vector in the direction of the local relative velocity. Using such models omits most of the particle-to-particle drag variation and the entirety of the transverse lift.
\subsection{Force scaling factor, $F_\mathrm{s}$}
\label{subsec:mean_drag_scaling}

Following the force decomposition in Eq.~\ref{Eq:general_form}, $F_\mathrm{s}$ establishes the primary reference scale for the hydrodynamic force. Rather than representing the exact force vector on an individual particle, $F_\mathrm{s}$ captures the baseline magnitude expected from the local flow regime and the particle configuration. To construct this baseline scale, we parameterize it using volume-filtered indicators that characterize the flow regime and the packing density.
To characterize the flow regime, we define the filtered particle Reynolds number based on the relative filtered velocity $\boldsymbol{u}_\mathrm{r}$ (Eq.~\ref{eq:rel_vel_and_grad}) as follows:
\begin{equation}
    \overline{\mathrm{Re}}_\mathrm{p} = \frac{\rho_\mathrm{f} \left\| \boldsymbol{u}_\mathrm{r} \right\| d_\mathrm{p}}{\mu_\mathrm{f}}.
    \label{eq:Rep_filtered}
\end{equation}
As shown in \citet{vanWachem2025}, $\overline{\mathrm{Re}}_\mathrm{p}$ can be approximately related to an unfiltered particle Reynolds number in the case of a single particle using the following relation:
\begin{equation}
    \mathrm{Re}_\mathrm{p} = \left(\frac{1 + k_{\sigma} k_{\mathrm{Re}}}{\mathrm{erfc}\left(1 / (2\sqrt{2}\sigma')\right)} \right) \overline{\mathrm{Re}}_\mathrm{p},
\end{equation}
where $\sigma'$ is the non-dimensional filter width defined as:
\begin{equation}
    \sigma' = \frac{\sigma}{d_\mathrm{p}}.
\end{equation}
The correction factors $k_\sigma$ and $k_\mathrm{Re}$, which relate the filtered and unfiltered particle Reynolds numbers, are formulated as:
\begin{equation}
k_\sigma = \frac{1}{2} \left( \frac{b_0 (\sigma' - 0.5)^{b_1}}{1 + b_0 (\sigma' - 0.5)^{b_1}} - 1 \right),
\label{eq:k_sigma}
\end{equation}
\begin{equation}
k_\mathrm{Re} = \frac{1}{2} \left( 1 + \mathrm{erf}\left(b_2 \log_{10}(\overline{\mathrm{Re}}_\mathrm{p}) - b_3\right) \right),
\label{eq:k_re}
\end{equation}
with the corresponding empirical coefficients $b_0$ through $b_3$ summarized in Table~\ref{tab:coefficients_b}.
To account for the local packing density, we evaluate the particle volume fraction deviation field of Eq.~\ref{eq:delta_epsilon_field} at the center of the $m$-th particle ($\boldsymbol{x} = \boldsymbol{x}_{\mathrm{p},m}$):
\begin{align}
\delta_{\varepsilon,m}  &= \varepsilon_{\mathrm{p},m} - \varepsilon_{\mathrm{p}}^{*} \vert_{r=0} \nonumber\\
&= \varepsilon_{\mathrm{p},m} - \left[ \mathrm{erf}\left(\frac{1}{2\sqrt{2}\sigma'}\right) - \frac{\exp\left({-1}/{(8\sigma'^2)}\right)}{\sigma'\sqrt{2\pi}} \right] \nonumber \\
&= \sum_{\substack{q=1 \\ q \neq m}}^{N_\mathrm{p}} \left[ \frac{\mathrm{erf}(A_q) - \mathrm{erf}(B_q)}{2} + \frac{\exp(-A_q^2) - \exp(-B_q^2)}{\sqrt{\pi}(A_q + B_q)} \right],
\label{eq:delta_epsilon}
\end{align}
which measures the deviation of the particle volume fraction from the single-particle value. For a single isolated particle, $\delta_\varepsilon \to 0$. It must be noted that this expression is only valid for the case of spherical particles, and under the assumption of a Gaussian filtering kernel as defined in Eq.~\ref{eq:filter_kernel}. It is also worth noting that, since $\delta_\varepsilon$ depends only on $\varepsilon_\mathrm{p}$ and $\sigma'$, it can be calculated analytically at any filter width. We leverage this flexibility by evaluating $\delta_\varepsilon$, along with its spatial derivatives, at $\sigma' = 0.5$ to capture the maximum local structural information (Section~\ref{sec:data_extraction}).

With $\mathrm{Re}_\mathrm{p}$ and $\delta_\varepsilon$ defined, we can formulate a correlation for the magnitude scaling factor $F_\mathrm{s}$. Following a procedure similar to the work of \citet{vanWachem2025}, which was inspired by the homogeneous suspension drag model of \citet{Tenneti2011}, $F_\mathrm{s}$ is expressed as:
\begin{equation}
\begin{aligned}
F_\mathrm{s} = 3\pi \mu_\mathrm{f} d_\mathrm{p} \lVert \boldsymbol{u}_\mathrm{r} \rVert \Bigg[ &\left(\frac{1 + k_{\sigma} k_{\mathrm{Re}}}{\mathrm{erfc}\left(1 / (2\sqrt{2}\sigma')\right)} \right)^2 \frac{C_\mathrm{D} \overline{\mathrm{Re}}_\mathrm{p}}{24 (1-\delta_\varepsilon)^3} + a_0 \frac{\delta_\varepsilon}{(1-\delta_\varepsilon)^3} \Big. \\
&\Big. + a_1 \frac{\delta_\varepsilon^{1/3}}{(1-\delta_\varepsilon)^4} + \delta_\varepsilon^{a_4} \overline{\mathrm{Re}}_\mathrm{p} \left( a_2 + a_3 \frac{\delta_\varepsilon^{a_5}}{(1-\delta_\varepsilon)^2} \right) \Bigg],
\end{aligned}
\label{eq:updated_drag}
\end{equation}
where $C_\mathrm{D}$ is the standard Schiller--Naumann drag coefficient for a single spherical particle \citep{Schiller1933}:
\begin{equation}
C_\mathrm{D} = \frac{24}{\mathrm{Re}_\mathrm{p}}(1+0.15\mathrm{Re}_\mathrm{p}^{0.687}).  
\end{equation}
The key difference in Eq.~\ref{eq:updated_drag} when compared against the filtered drag correlation in \citet{vanWachem2025} is the prefactor in the term including $C_\mathrm{D}$. Including this prefactor ensures that $F_\mathrm{s}$ reduces to the filtered Schiller-Naumann drag correlation as $\delta_\varepsilon \to 0$ at any $\sigma'$, corresponding to an isolated particle. The coefficients $a_0$ through $a_5$ are determined using the L-BFGS optimization algorithm \citep{Byrd1996} by minimizing the mean absolute relative error of the force, defined as:
\begin{equation}
    E_F = \frac{1}{N_\mathrm{p}} \sum_{q=1}^{N_\mathrm{p}} \left| \frac{ \boldsymbol{F}_{\mathrm{h},q} \cdot \boldsymbol{e}_{\parallel,q} - F_{\mathrm{s},q}}{\boldsymbol{F}_{\mathrm{h},q} \cdot \boldsymbol{e}_{\parallel,q}} \right|,
\end{equation}
where $F_{\mathrm{s},q}$ is the scaling force of the $q$-th particle as predicted by Eq.~\ref{eq:updated_drag}. The term $\boldsymbol{F}_{\mathrm{h},q} \cdot \boldsymbol{e}_{\parallel,q}$ represents the hydrodynamic force of the $q$-th particle from PR-DNS projected in the direction of the relative filtered velocity, $\boldsymbol{e}_{\parallel,q} = \boldsymbol{u}_{\mathrm{r},q} / \lVert \boldsymbol{u}_{\mathrm{r},q} \rVert$, evaluated at the center of the same particle. The optimum coefficients, $a_0 \ldots a_5$, are reported in Table~\ref{tab:coefficients_a} for different values of $\sigma'$. A mean maximum error ($E_F$) of $29.5\%$ across all $\sigma^{\prime}$ values is observed using the correlation in Eq.~\ref{eq:updated_drag} in predicting individual forces on the particles. Particles in the intermediate global volume-fraction of $\langle\varepsilon_\mathrm{p}\rangle = 0.1$ show errors up to $50\%$ at $\sigma^{\prime} = 5$.

\begin{table}
\centering
\begin{tabular}{cccc}
\toprule
$b_0$ & $b_1$ & $b_2$ & $b_3$ \\
\midrule
1.1076 & 1.0359 & 0.8220 & 0.2135 \\
\bottomrule
\end{tabular}
\caption{Coefficients for the empirical correlation factors $k_\sigma$ and $k_\mathrm{Re}$.}
\label{tab:coefficients_b}
\end{table}
\begin{table}
\centering
\begin{tabular}{ccccccc}
\toprule
$\sigma'$ & $a_0$ & $a_1$ & $a_2$ & $a_3$ & $a_4$ & $a_5$ \\
\midrule
0.5 & 34.6786 & -0.7011 & 0.1411 & 13.7637 & 0.5277 & 3.0732 \\
1.0 & 36.6952 & -1.3080 & 0.0482 & 8.0738 & 0.3077 & 2.6989 \\
2.0 & 36.8644 & -1.5047 & 0.2782 & 14.1702 & 0.9380 & 2.7308 \\
3.0 & 37.1267 & -1.5282 & 1.5697 & 37.8360 & 1.6306 & 3.3429 \\
4.0 & 36.8189 & -1.3549 & -2.7178 & 4.2263 & 2.0644 & 0.0000 \\
5.0 & 37.5909 & -1.5719 & 1.1864 & 26.8999 & 1.5232 & 3.0206 \\
\bottomrule
\end{tabular}
\caption{Empirical coefficients $a_0$ through $a_5$ for the mean drag scaling factor $F_\mathrm{s}$ as a function of the non-dimensional filter width $\sigma'$.}
\label{tab:coefficients_a}
\end{table}
\subsection{Equivariance of the hydrodynamic force model}
\label{subsec:equivariance}
A core requirement of the hydrodynamic force formulation is maintaining strict physical consistency under coordinate transformations. More specifically, the model must respect the geometric symmetry and equivariance properties associated with rigid body transformations in three-dimensional Euclidean space, belonging to the Euclidean group $E(3)$, which includes spatial rotations, reflections and translations. In other words, if the direction of the relative velocity is changed, the direction of the resulting force must change accordingly.
A mapping $\boldsymbol{\mathcal{F}}$ is equivariant under the Euclidean group $E(3)$ if any symmetry operation $g \in E(3)$ applied to the input features results in a corresponding, consistent transformation of an element in the output space. Denoting the respective representation operators acting on the input feature space and the output space as $\boldsymbol{\Lambda}_{\mathrm{in}}(g)$ and $\boldsymbol{\Lambda}_{\mathrm{out}}(g)$, respectively, this condition translates to~\citep{Geiger2022,Batzner2022}:
\begin{equation}
\boldsymbol{\mathcal{F}}\left(\boldsymbol{\Lambda}_{\mathrm{in}}(g) \mathbf{x}\right) = \boldsymbol{\Lambda}_{\mathrm{out}}(g) \boldsymbol{\mathcal{F}}(\mathbf{x}), \quad \forall g \in E(3),
\end{equation}
where $\mathbf{x}$ represents the input features.
That means, if we apply a coordinate transformation operator (such as a rotation and/or reflection matrix $\boldsymbol{R} \in O(3)$) to the model inputs, the output vector must respond in a consistent manner such that:
\begin{equation}
    \boldsymbol{F}_\mathrm{h}(s_1, \dots, \boldsymbol{R}\mathbf{v}_1, \dots, \boldsymbol{R}\mathbf{T}_1\boldsymbol{R}^\top, \dots) = \boldsymbol{R} \boldsymbol{F}_\mathrm{h}(s_1, \dots, \mathbf{v}_1, \dots, \mathbf{T}_1, \dots),
\end{equation}
where $s_k$, $\mathbf{v}_k$, and $\mathbf{T}_k$ represent scalars, vectors, and second-order tensors in the model inputs, respectively. Note that for orthogonal transformations ($\boldsymbol{R}^{-1} = \boldsymbol{R}^\top$), the tensor transformation simplifies accordingly.

In Eq.~\ref{Eq:general_form}, the hydrodynamic force vector is decomposed into a scalar scaling factor and a non-dimensional vector coefficient. The scalar part, $F_\mathrm{s}$, relies exclusively on scalars and invariant norms of vectors and tensors, which remain unchanged under any rotation, ensuring that $F_\mathrm{s}$ is frame-invariant. In contrast, the directional information of the force is captured exclusively through the vector component, $\boldsymbol{H}_\mathrm{p}$. For the total hydrodynamic force vector $\boldsymbol{F}_\mathrm{h}$ to transform properly under rotations, $\boldsymbol{H}_\mathrm{p}$ must be equivariant. This restriction governs how $\boldsymbol{H}_\mathrm{p}$ is modeled, as detailed in the subsequent sections.

\section{Equivariant neural networks framework}
\label{sec:ml_framework}
\label{sec:e3nn}
The vector coefficient $\boldsymbol{H}_\mathrm{p}$ is modeled via a data-driven closure based on the extracted volume-filtered quantities. As established in Section~\ref{subsec:equivariance}, physical consistency requires this functional mapping to be strictly equivariant under the Euclidean group $E(3)$. Conventional multilayer perceptrons (MLPs), however, cannot structurally respect $E(3)$ transformations. At best, an ordinary MLP can only attempt to learn these symmetries through extensive data augmentation by rotating the training data~\citep{Seyed-Ahmadi2022}. This approach incurs substantial computational overhead and offers no guarantee of exact equivariance. To enforce this symmetry strictly and by construction, we build an $E(3)$-equivariant neural network utilizing the \texttt{e3nn} framework \citep{Geiger2022}, where the architecture operates directly on the $O(3)$ irreducible representations of the features.
\subsection{Feature normalization and irreducible representations}
\label{subsubsec:irreps_formulation}
Input and output features are organized as irreducible representations (irreps) of $O(3)$, designated by the notation $l^p$~\citep{Tung1985, Geiger2022}. The integer $l \ge 0$ defines the rotational order: $l=0$ represents scalars, $l=1$ represents vectors, and $l=2$ represents symmetric traceless tensors, each having dimension $2l+1$. The superscript $p \in \{\mathrm{e}, \mathrm{o}\}$ indicates parity under coordinate reflection, where $\mathrm{e}$ denotes even parity and $\mathrm{o}$ denotes odd parity. Even parity denotes invariance under coordinate reflection, whereas odd parity denotes sign reversal. In the following, the extracted volume-filtered quantities are decomposed into their corresponding irreps along with normalization to make all features dimensionless.\\

\noindent\textbf{\textit{Scalar invariants ($0^\mathrm{e}$):}}
These are quantities invariant under both spatial rotations and coordinate reflections ($l=0$, even parity). These comprise the logarithmic filtered particle Reynolds number $\log_{10}(\overline{\mathrm{Re}}_\mathrm{p})$, the particle volume fraction deviation $\delta_\varepsilon$ as defined in Eq.~\ref{eq:delta_epsilon}, the normalized filter width $\sigma'$, the trace of the normalized relative filtered velocity gradient tensor $({d_\mathrm{p}}/{\|\boldsymbol{u}_\mathrm{r}\|}) \mathrm{Tr}(\mathbf{J})$ which is equivalent to the divergence, and the trace of the particle volume fraction deviation Hessian $d_\mathrm{p}^2 \mathrm{Tr}(\nabla \otimes \nabla \delta_\varepsilon)$.\\

\noindent\textbf{\textit{Vectors ($1^\mathrm{o}$):}} These are directional quantities that invert with coordinate reflections ($l=1$, odd parity). These include the relative filtered velocity direction $\boldsymbol{u}_\mathrm{r}/\|\boldsymbol{u}_\mathrm{r}\|$, and the normalized gradient of the particle volume fraction deviation $d_\mathrm{p} \nabla \delta_\varepsilon$. The output feature, $\boldsymbol{H}_\mathrm{p}$, also belongs to this category and is already non-dimensional by definition.\\

\noindent\textbf{\textit{Pseudovectors ($1^\mathrm{e}$):}}
These are vectors that remain invariant under coordinate reflection ($l=1$, even parity). This category comprises the normalized relative filtered vorticity vector,
\begin{equation}
    \frac{d_\mathrm{p}}{\|\boldsymbol{u}_\mathrm{r}\|} \nabla \times \boldsymbol{u}_\mathrm{r},
\end{equation}
which represents the axial vector associated with the antisymmetric (rotational) component of the normalized relative filtered velocity gradient tensor.\\

\noindent\textbf{\textit{Deviatoric rank-2 tensors ($2^\mathrm{e}$):}}
These are symmetric, traceless second-order tensors containing five independent components ($l=2$, even parity). Two quantities belong to this representation: The normalized relative deviatoric rate-of-strain tensor,
\begin{equation}
    \frac{d_\mathrm{p}}{\|\boldsymbol{u}_\mathrm{r}\|} \mathrm{dev}(\mathbf{J}) \equiv \frac{d_\mathrm{p}}{\|\boldsymbol{u}_\mathrm{r}\|} \left[ \frac{1}{2} \left( \mathbf{J} + \mathbf{J}^\top \right) - \frac{1}{3} \mathrm{Tr}\left(\mathbf{J}\right) \mathbf{I} \right],
\end{equation}
and the traceless Hessian of the particle volume fraction deviation,
\begin{equation}
    d_\mathrm{p}^2\,\mathrm{dev}(\nabla \otimes \nabla \delta_\varepsilon) = d_\mathrm{p}^2 \left( \nabla \otimes \nabla \delta_\varepsilon - \frac{1}{3} \mathrm{Tr}(\nabla \otimes \nabla \delta_\varepsilon) \mathbf{I} \right).
\end{equation}%
In practice, the Cartesian relative filtered velocity gradient and volume fraction deviation Hessian tensors are projected onto the orthonormal real spherical basis of each irrep using the mapping implemented in \texttt{e3nn.io.CartesianTensor} \citep{Geiger2022}, which guarantees norm preservation between Cartesian and irreducible spaces. The details of the mapping from Cartesian to irreducible spaces are summarized in Appendix~\ref{sec:mapping_irreps}.

Concatenating all normalized input features defines the complete input representation space:
\begin{equation}
    \mathcal{I}_\mathrm{in} = 5\times 0^\mathrm{e} \oplus 1\times 1^\mathrm{e} \oplus 2\times 1^\mathrm{o} \oplus 2\times 2^\mathrm{e},
    \label{eq:irreps_in}
\end{equation}
which spans $5(1) + 1(3) + 2(3) + 2(5) = 24$ channels. The network maps this space to the vector output $\mathcal{I}_\mathrm{out} = 1\times 1^\mathrm{o}$.
\subsection{Network architecture}
\label{subsubsec:network_architecture}
\begin{figure}
    \centering
    \includegraphics[width=\textwidth]{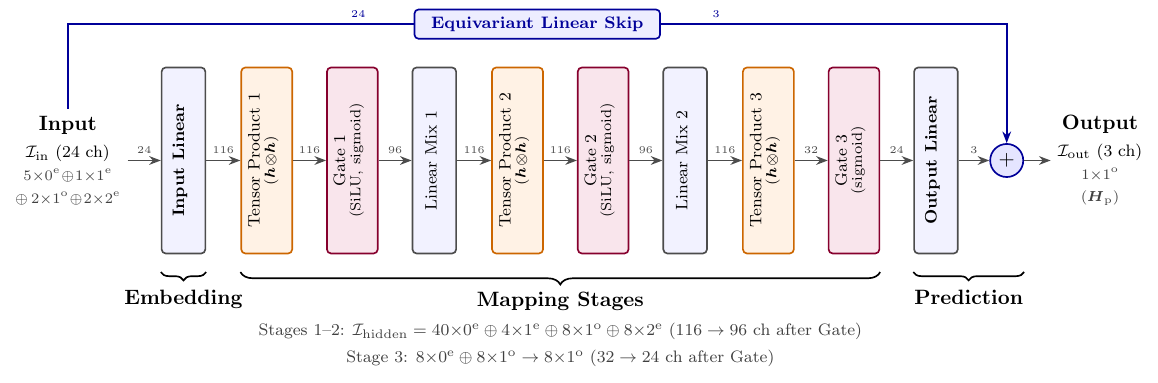}
    \caption{Schematic of the $E(3)$-equivariant neural network architecture showing the gated mapping stages and the parallel global linear skip connection mapping to the output vector $\mathcal{I}_\mathrm{out} = 1\times 1^\mathrm{o}$.}
    \label{fig:e3nn_arch}
\end{figure}

The network is implemented in PyTorch \citep{Paszke2019} using the \texttt{e3nn} library \citep{Geiger2022}. The architecture comprises a sequence of equivariant hidden mapping stages, a global linear skip connection from the input directly to the final layer, and an equivariant linear projection onto the target space $\mathcal{I}_\mathrm{out}$, as illustrated in Fig.~\ref{fig:e3nn_arch}. An initial equivariant linear layer lifts the input representation $\mathcal{I}_\mathrm{in}$ (24 channels) into the network trunk. The intermediate representation across these stages is maintained as
\begin{equation}
    \mathcal{I}_\mathrm{hidden} = 40\times 0^\mathrm{e} \oplus 4\times 1^\mathrm{e} \oplus 8\times 1^\mathrm{o} \oplus 8\times 2^\mathrm{e},
\end{equation}
spanning $40(1) + 4(3) + 8(3) + 8(5) = 116$ channels. The selection of three stages and this hidden channel capacity follows systematic experimentation across network depth and intermediate representation width until a diminishing return in terms of accuracy is reached.

In the first two stages, features undergo three consecutive operations: (\romannumeral 1) a symmetric self-tensor-product layer, which evaluates all unique symmetry-allowed bilinear contractions between features using Clebsch--Gordan decompositions \citep{thomas2018, Geiger2022}. This couples distinct geometric orders (evaluating vector--vector dot and cross products, as well as vector--tensor contractions) to generate nonlinear geometric interactions while strictly preserving $O(3)$ equivariance. (\romannumeral 2) Gated non-linearity, which introduces nonlinear activation without distorting spatial orientation. In this layer, the scalars in the intermediate representation are partitioned into two groups: the first group contains $20$ scalars activated using the smooth Sigmoid Linear Unit ($\mathrm{SiLU}$), while the remaining $20$ scalars act as auxiliary gates activated via a logistic sigmoid function to modulate the amplitudes of the directional and tensorial channels ($4{\times}1^\mathrm{e} \oplus 8{\times}1^\mathrm{o} \oplus 8{\times}2^\mathrm{e}$) without altering their spatial directions. Finally, (\romannumeral 3) an equivariant linear layer mixes channels sharing identical order $l$ and parity $p$ and restores the hidden representation back to $\mathcal{I}_\mathrm{hidden}$ ($116$ channels). Since the readout layer projects exclusively onto odd vectors ($1^\mathrm{o}$), the third stage is trimmed to output only $8{\times}0^\mathrm{e} \oplus 8{\times}1^\mathrm{o}$ ($32$ channels) followed by a sigmoid-only gate ($8{\times}1^\mathrm{o}$, $24$ channels) feeding directly into the output linear projection.

In parallel to the hidden mapping stages, a global linear skip connection maps the input channels directly to the target space via an equivariant linear layer. This skip connection ensures that the model naturally satisfies the single-particle limit: in the dilute regime where filtered velocity gradients and volume fraction deviation gradients vanish, the hydrodynamic force asymptotically reduces to the baseline drag exerted on an isolated sphere aligned with the relative velocity direction. The linear skip connection provides an unhindered path mapping the input filtered velocity direction directly to $\boldsymbol{H}_\mathrm{p}$, establishing an exact linear inductive bias.

\subsection{Training strategy and data splitting}
\label{subsubsec:training_procedure}
The network is trained in an end-to-end supervised framework by minimizing the mean squared error (MSE) between the predicted force coefficient vector and the ground-truth values obtained from the PR-DNS dataset normalized by $F_\mathrm{s}$. Since the force coefficient is a vector ($1^\mathrm{o}$), computing the squared Euclidean norm of the vector discrepancy evaluates to a scalar invariant ($0^\mathrm{e}$). This ensures that the optimization objective is inherently frame-independent.

As detailed in Section~\ref{sec:prdns_setup}, the volume-filtered PR-DNS dataset comprises three independent simulation realizations for each combination of $\mathrm{Re}_s$ and $\langle \varepsilon_\mathrm{p} \rangle$. Rather than relying on unconstrained random sampling, data partitioning is performed at the realization level and independently of the filter width $\sigma'$, ensuring that any given particle, along with all of its associated filtering levels, belongs exclusively to the training, validation, or test set. In the adopted 3-fold cross-validation scheme, two realizations per $(\mathrm{Re}_s, \langle \varepsilon_\mathrm{p} \rangle)$ pair are allocated entirely to training, while the particles of the third realization are split equally between validation and testing. This results in an overall train--validation--test ratio of $4:1:1$, with the held-out realization rotated across the three folds. To prevent early-epoch gradient spikes across the cascaded tensor-product layers and to suppress late-epoch validation-loss oscillations, gradient-norm clipping ($\|\nabla \mathcal{L}\|_2 \le 1.0$), a cosine-annealing learning-rate schedule ($10^{-2} \to 10^{-3}$ over $12{,}000$ epochs), and an exponential moving average (EMA) of the model weights (decay $0.99$, $100$-epoch warm-up) are employed. The training details and hyperparameters are summarized in Table~\ref{tab:training_hyperparams}.

The training set is also augmented with replicated copies of isolated single-particle PR-DNS reference data, which includes $30$ operating points spanning $\mathrm{Re}_\mathrm{p} \in \{1, 10, 50, 100, 200\}$ and $\sigma/d_\mathrm{p} \in \{0.5, 1, 2, 3, 4, 5\}$. Replicating these samples increases their weight in the MSE loss function relative to the much larger particle-assembly dataset. These isolated particle data points ensure that the network recovers the single-particle limit where the hydrodynamic force reduces purely to drag aligned with the relative filtered fluid velocity.

\begin{table}
    \centering
    \begin{tabular}{ll}
        \toprule
        \textbf{Parameter / Setting} & \textbf{Value / Specification} \\
        \midrule
        Objective loss criterion           & Mean Squared Error (MSE) \\
        Numerical precision                & Double precision (\texttt{float64}) \\
        Optimizer                          & AdamW (weight decay $10^{-2}$) \\
        Learning-rate schedule             & Cosine annealing ($10^{-2} \to 10^{-3}$, $T_{\max} = 12{,}000$) \\
        Weight averaging                   & EMA (decay $0.99$, warm-up $100$ epochs) \\
        Gradient clipping                  & Global $L_2$ norm $\le 1.0$ \\
        Mini-batch size                    & $4{,}096$ \\
        Dataset split (train : val : test) & $4 : 1 : 1$ (realization-level) \\
        Validation scheme                  & 3-fold cross-validation (disjoint folds) \\
        Early stopping                     & Patience $1{,}500$ epochs (after $1{,}000$ warm-up epochs) \\
        \bottomrule
    \end{tabular}
    \caption{Optimization hyperparameters and dataset configuration for the equivariant neural network training.}
    \label{tab:training_hyperparams}
\end{table}

\section{Results and discussion}
\label{sec:results}

In this section, the predictive capability of the proposed model is assessed \textit{a priori} against the PR-DNS dataset. The model predictions are evaluated directly using the non-dimensional force coefficient vector $\boldsymbol{H}_{\mathrm{p}} = \boldsymbol{F}_{\mathrm{h}}/F_{s}$. By normalizing the hydrodynamic force by $F_{s}$, operating conditions $(\mathrm{Re}_s, \langle\varepsilon_\mathrm{p}\rangle)$ with larger dimensional forces do not dominate the error statistics. Instead of separating the force into an ensemble mean and fluctuating component (which is undefined for arbitrary subsets of a finite particle assembly), the error is computed directly on the force coefficient vector.

\subsection{Error metrics}
\label{sec:R2}

In order to quantify the predictive capability for drag and lift separately, $\boldsymbol{H}_{\mathrm{p},q}$ is decomposed relative to the local relative filtered velocity direction $\boldsymbol{e}_{\parallel,q}$ (see Section~\ref{subsec:mean_drag_scaling}). The streamwise drag contribution is obtained by projecting $\boldsymbol{H}_{\mathrm{p},q}$ onto $\boldsymbol{e}_{\parallel,q}$, which depends only on the relative filtered velocity and is therefore identical in both the PR-DNS reference data and the model predictions. The remaining transverse lift vector in the perpendicular (cross-stream) plane is given by
\begin{equation}
    \boldsymbol{H}_{\mathrm{p},\perp,q} = \boldsymbol{H}_{\mathrm{p},q} - \left(\boldsymbol{H}_{\mathrm{p},q} \cdot \boldsymbol{e}_{\parallel,q}\right)\boldsymbol{e}_{\parallel,q}.
    \label{eq:hp_perp}
\end{equation}
Because there is no unique reference direction in the perpendicular plane for random particle assemblies, working with the full two-dimensional transverse vector $\boldsymbol{H}_{\mathrm{p},\perp,q}$ avoids introducing an arbitrary coordinate basis in the cross-stream plane.

Using this decomposition, three metrics are defined to evaluate the predictive capability of the models. Firstly, the predictive capability for the streamwise component (drag) is measured using the coefficient of determination
\begin{equation}
    R_{\parallel}^2 = 1 - \frac{\sum_{q=1}^{N_\mathrm{p}} \left[ \left( \boldsymbol{H}_{\mathrm{p},q}^{\mathrm{DNS}} - \boldsymbol{H}_{\mathrm{p},q}^{\mathrm{pred}} \right) \cdot \boldsymbol{e}_{\parallel,q} \right]^2}{\sum_{q=1}^{N_\mathrm{p}} \left[ \boldsymbol{H}_{\mathrm{p},q}^{\mathrm{DNS}} \cdot \boldsymbol{e}_{\parallel,q} - \left\langle \boldsymbol{H}_{\mathrm{p}}^{\mathrm{DNS}} \cdot \boldsymbol{e}_{\parallel} \right\rangle \right]^2},
    \label{eq:r2_drag}
\end{equation}
where $N_\mathrm{p}$ is the number of particles considered, the superscripts $\mathrm{DNS}$ and $\mathrm{pred}$ refer to the PR-DNS and predicted values, respectively, and the angled brackets $\langle \cdot \rangle$ represent the sample mean of the $N_\mathrm{p}$ particles.

Secondly, the predictive capability for the perpendicular lift is assessed using the cross-stream vector coefficient of determination
\begin{equation}
    R_{\perp}^2 = 1 - \frac{\sum_{q=1}^{N_\mathrm{p}} \left\| \boldsymbol{H}_{\mathrm{p},\perp,q}^{\mathrm{DNS}} - \boldsymbol{H}_{\mathrm{p},\perp,q}^{\mathrm{pred}} \right\|^2}{\sum_{q=1}^{N_\mathrm{p}} \left\| \boldsymbol{H}_{\mathrm{p},\perp,q}^{\mathrm{DNS}} - \left\langle \boldsymbol{H}_{\mathrm{p},\perp}^{\mathrm{DNS}} \right\rangle \right\|^2}.
    \label{eq:r2_lift}
\end{equation}
Because the squared Euclidean norm in Eq.~\eqref{eq:r2_lift} is invariant to rotations around $\boldsymbol{e}_{\parallel,q}$, $R_{\perp}^2$ accounts for both transverse force components equally in a coordinate-independent manner and penalizes errors in both lift magnitude and direction.

Finally, to isolate directional agreement in the perpendicular plane independently of force magnitude, the local lift unit vector is defined as $\boldsymbol{e}_{\perp,q} = \boldsymbol{H}_{\mathrm{p},\perp,q} / \left\| \boldsymbol{H}_{\mathrm{p},\perp,q} \right\|$. The alignment between the true and predicted lift directions is then quantified using the mean cosine similarity
\begin{equation}
    S_c = \frac{1}{N_\mathrm{p}} \sum_{q=1}^{N_\mathrm{p}} \boldsymbol{e}_{\perp,q}^{\mathrm{DNS}} \cdot \boldsymbol{e}_{\perp,q}^{\mathrm{pred}},
    \label{eq:cosine_similarity}
\end{equation}
which varies from $-1$ to $1$, where $-1$ represents opposing lift directions and $1$ represents perfect alignment. A value of $0$ indicates that the prediction and the ground truth are orthogonal.
\subsection{Neural network predictions}
\label{sec:e3nn_results}
\begin{figure}
    \centering
    \includegraphics[width=\textwidth]{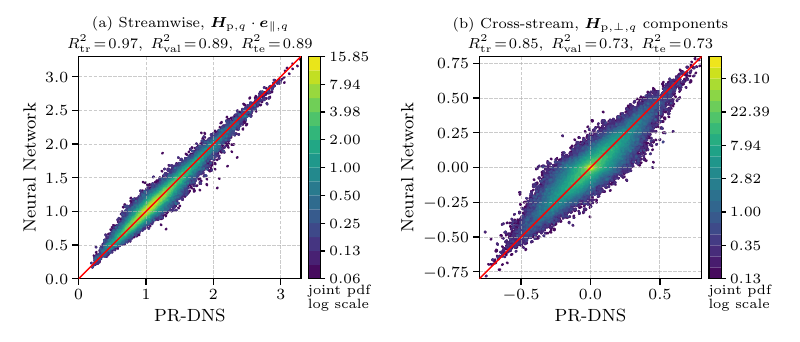}
    \caption{Joint probability density functions comparing the PR-DNS reference values against the equivariant neural network predictions for Fold~0 across all evaluated particles (training, validation, and test sets combined): (a) streamwise drag component $\boldsymbol{H}_{\mathrm{p},q} \cdot \boldsymbol{e}_{\parallel,q}$, and (b) pooled orthogonal projections of the cross-stream vector $\boldsymbol{H}_{\mathrm{p},\perp,q}$ in the plane normal to $\boldsymbol{e}_{\parallel,q}$. The red solid line indicates exact agreement, and the reported $R^2$ values correspond to the individual training, validation, and test splits.}
    \label{fig:e3nn_joint_pdf}
\end{figure}

We first interpret the predictive performance of the trained equivariant network by comparing the joint PDFs of the PR-DNS data to those predicted by the model in the best-performing fold (Fold~0), shown in Fig.~\ref{fig:e3nn_joint_pdf}. Here, within each subfigure, all particles from the training, validation, and test sets have been combined. However, the $R^2$ values given in each subfigure refer to each split individually. In the streamwise direction (drag), the main density of points follows the red diagonal closely for values between $0.2$ and $3.0$. There is no bias seen at low or high values of streamwise component (drag). In the cross-stream directions, it can be seen that the predictions remain well distributed along the diagonal. This shows that the equivariant network is able to predict the variation in transverse force between different particles. Comparing the streamwise and cross-stream components (lift), there is an increased spread in the predicted results around the diagonal in the cross-stream directions, and a decline in performance is observed.

The results of the cross-validation for the streamwise $R_{\parallel}^2$, cross-stream vector $R_{\perp}^2$, and average cosine similarity $S_c$ across all folds are shown in Table~\ref{tab:e3nn_folds}. The model performs better on the training set than on the validation and test sets in all cases, while the validation and test results are very similar. This demonstrates good generalization capabilities of the model, and indicates that the validation set accurately reflects the performance on the test data. As expected from Fig.~\ref{fig:e3nn_joint_pdf}, prediction quality is higher in the streamwise direction than in the cross-stream directions. Despite this, the high cosine similarity values for all splits indicate that the orientation of the cross-stream lift is well predicted by the model. 

Comparing the different folds, Fold~0 and Fold~1 exhibit very similar trends across all metrics, indicating that our data splitting strategy has little impact on the model. However, Fold~2 shows moderately reduced performance in both validation and testing. Although the $(\mathrm{Re}_s, \langle\varepsilon_\mathrm{p}\rangle)$ used are evenly distributed between the folds, they are separated into groups according to different PR-DNS realizations. As each PR-DNS realization is a unique random arrangement of a finite number of particles, there is natural variability in the flow structures and force distribution experienced. Although the overall force variance is similar across all folds, the held-out realizations in Fold~2 contain the most extreme force values in the dataset, requiring the model to extrapolate beyond its training range. Consequently, despite reducing the learning rate and applying gradient clipping, the validation loss of this fold plateaus relatively sooner, limiting further improvement on the unseen snapshots. The Fold~2 model maintains good streamwise accuracy and reliably captures the cross-stream lift direction.
\begin{table}
    \centering
    \begin{tabular}{l ccc @{\hspace{1.4em}} ccc @{\hspace{1.4em}} ccc}
        \toprule
        & \multicolumn{3}{c}{Streamwise, $R_{\parallel}^2$} & \multicolumn{3}{c}{Cross-stream, $R_{\perp}^2$} & \multicolumn{3}{c}{Cosine similarity, $S_c$} \\[2pt]
        \cmidrule(lr){2-4} \cmidrule(lr){5-7} \cmidrule(lr){8-10}
        Fold & Train & Val & Test & Train & Val & Test & Train & Val & Test \\[4pt]
        \midrule
        Fold 0 & $0.97$ & $0.89$ & $0.89$ & $0.85$ & $0.73$ & $0.73$ & $0.77$ & $0.70$ & $0.69$ \\
        Fold 1 & $0.97$ & $0.88$ & $0.88$ & $0.86$ & $0.75$ & $0.72$ & $0.78$ & $0.72$ & $0.72$ \\
        Fold 2 & $0.95$ & $0.82$ & $0.82$ & $0.82$ & $0.55$ & $0.58$ & $0.75$ & $0.65$ & $0.65$ \\[4pt]
        \midrule
        Mean   & $0.96$ & $0.86$ & $0.86$ & $0.84$ & $0.68$ & $0.68$ & $0.77$ & $0.69$ & $0.69$ \\
        \bottomrule
    \end{tabular}
    \caption{Streamwise coefficient of determination, cross-stream coefficient of determination, and mean cosine similarity of the equivariant neural network across the three cross-validation folds.}
    \label{tab:e3nn_folds}
\end{table}

\begin{figure}
    \centering
    \includegraphics[width=\textwidth]{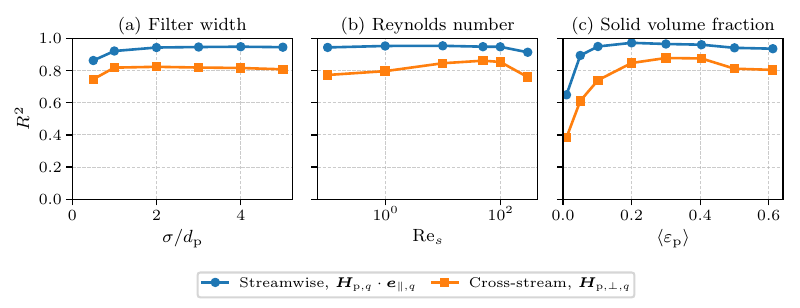}
    \caption{Streamwise drag coefficient of determination and cross-stream lift vector coefficient of determination for Fold~0 across all evaluated particles (training, validation, and test sets combined) as functions of (a)~the normalized filter width $\sigma/d_{\mathrm{p}}$, (b)~the mean particle Reynolds number $\mathrm{Re}_s$, and (c)~the global solid volume fraction $\langle\varepsilon_{\mathrm{p}}\rangle$.}
    \label{fig:e3nn_r2_regimes}
\end{figure}

In addition to the aggregate metrics given in Table~\ref{tab:e3nn_folds}, it is useful to examine how the predictive accuracy varies across the considered parameter space. Figure~\ref{fig:e3nn_r2_regimes} shows $R_{\parallel}^{2}$ and $R_{\perp}^{2}$ when evaluated over subsets of the datasets for Fold~0  at constant $\sigma/d_{\mathrm{p}}$, $\mathrm{Re}_{s}$, and $\langle\varepsilon_{\mathrm{p}}\rangle$ individually.

Varying the filter width (Fig.~\ref{fig:e3nn_r2_regimes}(a)) affects only the velocity-related inputs, whereas the volume-fraction terms are evaluated at a fixed $\sigma/d_{\mathrm{p}} = 0.5$. Surprisingly, the least accurate predictions occur at $\sigma/d_{\mathrm{p}} = 0.5$, despite the finer flow details retained under weaker spatial smoothing. A filter width smaller than the particle diameter is likely insufficient to capture larger-scale flow structures leaving the velocity gradients overly sensitive to sharp, localized flow variations near the particle surface. Increasing $\sigma/d_{\mathrm{p}}$ to $1$ improves both $R_{\parallel}^{2}$ and $R_{\perp}^{2}$. For larger filter widths up to $\sigma/d_{\mathrm{p}} = 5$, both metrics remain nearly constant, as the fixed-scale volume-fraction terms continue to adequately represent the local particle configuration despite the stronger flow filtering.

Across the range of Reynolds numbers studied (Fig.~\ref{fig:e3nn_r2_regimes}(b)), $R_{\parallel}^{2}$ remains approximately constant up to $\mathrm{Re}_{s} = 100$, while $R_{\perp}^{2}$ shows a modest improvement over the same interval. At $\mathrm{Re}_{s} = 300$, however, both metrics decline, with a more pronounced drop in the transverse direction. At this $\mathrm{Re}_{s}$, interacting particle wakes and associated complex flow field induce more force fluctuations that cannot be directly deduced from the particle arrangement.

With respect to the mean particle volume fraction (Fig.~\ref{fig:e3nn_r2_regimes}(c)), high predictive accuracy is maintained for moderate and dense suspensions ($\langle\varepsilon_{\mathrm{p}}\rangle \ge 0.1$) due to the well-defined gradients and Hessian curvatures of $\delta_\varepsilon$ in these arrangements. However, in the dilute arrangements ($\langle\varepsilon_{\mathrm{p}}\rangle < 0.1$), both $R_{\parallel}^{2}$ and $R_{\perp}^{2}$ drop substantially, reaching their minimum values at $\langle\varepsilon_{\mathrm{p}}\rangle = 0.01$. Remarkably, this decline is also evident when training particles are included in the analysis. Consequently, it is not a lack of training data that is responsible for this behavior, but rather the limited descriptive capacity of the single-scale features. At $\langle\varepsilon_{\mathrm{p}}\rangle = 0.01$, the mean particle separation is relatively large ($\langle\varepsilon_{\mathrm{p}}\rangle^{-1/3} d_{\mathrm{p}} \approx 4.6\,d_{\mathrm{p}}$), so the majority of neighboring particles lie outside the effective support of the $\sigma/d_{\mathrm{p}} = 0.5$ Gaussian kernel. A similar trend was observed by ~\citet{kim2024} using a wider filter ($\sigma/d_{\mathrm{p}} = 2.0$), where the filtered volume-fraction distribution remains roughly Gaussian down to $\langle\varepsilon_{\mathrm{p}}\rangle = 0.01$ but becomes severely skewed at $\langle\varepsilon_{\mathrm{p}}\rangle = 0.0015$, with the isolated-particle value forming a lower bound. Given that our features are evaluated with a filter four times narrower ($\sigma/d_{\mathrm{p}} = 0.5$) than that used in~\citet{kim2024}, this transition shifts to higher volume fractions and has already occurred at $\langle\varepsilon_{\mathrm{p}}\rangle = 0.01$. Although infrequent close-neighbor pairs within a random packing still produce a non-zero sample standard deviation through outlier contributions (Figs.~\ref{fig:vfrac_std}, \ref{fig:grad_std} and \ref{fig:hessian_std}), these analytical descriptors still vanish for the vast majority of particles. As a consequence, the long-range wake interactions acting between distant neighbors are not resolved by the model inputs.

Finally, the asymptotic behavior of the model is confirmed in the single-particle limit, where $\delta_{\varepsilon} = 0$ with vanishing gradient and Hessian, as reinforced during training through weighted data augmentation of single-particle PR-DNS. Across all single-particle undisturbed Reynolds numbers, $\mathrm{Re}_{\mathrm{p}} \in [1, 200]$, the predicted cross-stream components of $\boldsymbol{H}_{\mathrm{p}}$ remain negligible, in agreement with both flow symmetry and $O(3)$ equivariance. Meanwhile, the streamwise component of $\boldsymbol{H}_{\mathrm{p}}$ agrees closely with the single-particle PR-DNS data (within $0.9\%$) and deviates by up to $5\%$ from unity, with this slight deviation compensating for the empirical fit of $F_{\mathrm{s}}$. Additionally, full end-to-end equivariance of the trained model under arbitrary $O(3)$ transformations (rotations and reflections) was verified numerically to machine precision.

\subsection{Input feature importance}
\label{sec:feature_importance}
The sensitivity of the neural network predictions is quantified with respect to the input features using Expected Integrated Gradients \citep{Sundararajan2017, Erion2019}. Since the attribution method requires a scalar output and the Cartesian components of $\boldsymbol{H}_{\mathrm{p}}$ depend on the chosen coordinate system, the model is cast as a scalar-valued function $f(\boldsymbol{\xi})$, which corresponds either to the streamwise component $\boldsymbol{H}_{\mathrm{p},q} \cdot \boldsymbol{e}_{\parallel,q}$ or to the cross-stream magnitude $\|\boldsymbol{H}_{\mathrm{p},\perp,q}\|$. Here, the vector $\boldsymbol{\xi}$ is the concatenation of the input features ($D = 24$ irreducible representation channels) for a particle $q$ randomly selected from the held-out test set. Feature attributions are evaluated relative to a reference input vector $\boldsymbol{\eta}$ drawn randomly from the training set. The resulting change in $f$ when inputs change from $\boldsymbol{\eta}$ to $\boldsymbol{\xi}$ is then calculated by integrating the directional derivative along the linear interpolation path $\boldsymbol{\gamma}(\alpha) = \boldsymbol{\eta} + \alpha(\boldsymbol{\xi} - \boldsymbol{\eta})$, where $\alpha \in [0, 1]$:
\begin{equation}
    f(\boldsymbol{\xi}) - f(\boldsymbol{\eta})
    = \int_0^1 \frac{\mathrm{d}}{\mathrm{d}\alpha} f\!\left(\boldsymbol{\gamma}(\alpha)\right)\mathrm{d}\alpha
    = \sum_{d=1}^{D} \underbrace{(\xi_d - \eta_d) \int_0^1 \frac{\partial f}{\partial \xi_d}\!\left(\boldsymbol{\eta} + \alpha(\boldsymbol{\xi} - \boldsymbol{\eta})\right)\mathrm{d}\alpha}_{\mathrm{IG}_d(\boldsymbol{\xi};\,\boldsymbol{\eta})}.
    \label{eq:ig}
\end{equation}
We compute an ensemble average of Eq.~(\ref{eq:ig}) across a set of $100$ reference input vectors $\boldsymbol{\eta}$ sampled from the training data, under a common filter width $\sigma/d_{\mathrm{p}}$ to circumvent interpolation across different filter widths. This results in the Expected Integrated Gradients per channel $\phi_d(\boldsymbol{\xi}) = \langle \mathrm{IG}_d(\boldsymbol{\xi};\,\boldsymbol{\eta}) \rangle_{\mathrm{ref}}$. Then, we partition the $D = 24$ channels into sets based on their parent irreducible representation $g$:
\begin{equation}
    \phi_g(\boldsymbol{\xi}) = \sum_{d \in g} \phi_d(\boldsymbol{\xi}).
\end{equation}
The deviation of the model's output from the reference ensemble average can be expressed in terms of feature-wise attributions as follows:
\begin{equation}
    f(\boldsymbol{\xi}) - \langle f \rangle_{\mathrm{ref}} = \sum_{g} \phi_g(\boldsymbol{\xi}).
\end{equation}
The Expected Integrated Gradients are computed for $500$ randomly selected test particle inputs $\boldsymbol{\xi}$ per filter width ($3{,}000$ test particles in total). Since the trained network is differentiable, the input gradients $\partial f / \partial \xi_d$ are directly accessible via backpropagation. To assess the importance $I_g$ of a feature $g$, we compute its average absolute attribution value either across all $N_{\mathrm{test}} = 3{,}000$ test particles or separately at each filter width ($N_{\mathrm{test}} = 500$),
\begin{equation}
    I_g = \frac{1}{N_{\mathrm{test}}} \sum_{q=1}^{N_{\mathrm{test}}} \left|\phi_g(\boldsymbol{\xi}_q)\right|,
\end{equation}
and normalize the result by the sum over all features, so that the values are expressed in relative terms.

\begin{figure}
    \centering
    \includegraphics[width=\textwidth]{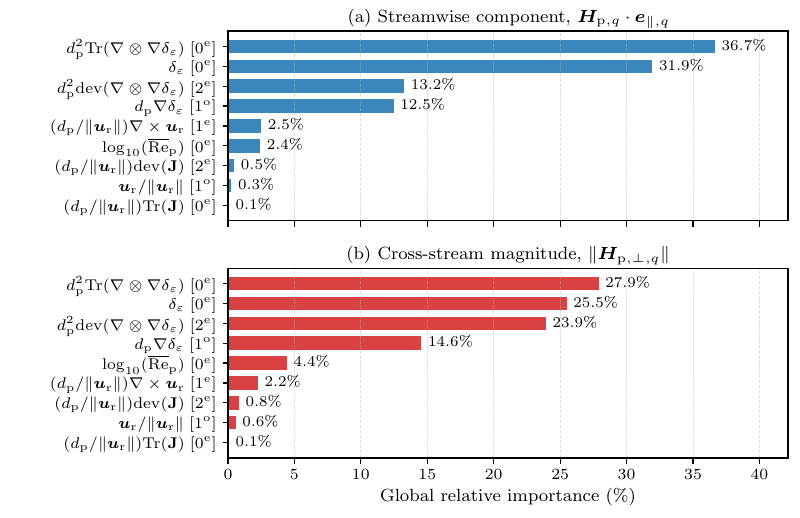}
    \caption{Feature attribution ranking based on global relative importance (\%) across all filter widths $\sigma/d_{\mathrm{p}}$ for Fold~0: (a)~streamwise component $\boldsymbol{H}_{\mathrm{p},q} \cdot \boldsymbol{e}_{\parallel,q}$ and (b)~cross-stream magnitude $\|\boldsymbol{H}_{\mathrm{p},\perp,q}\|$.}
    \label{fig:e3nn_eig_pooled}
\end{figure}

Figure~\ref{fig:e3nn_eig_pooled} illustrates the global relative feature importance. Features derived from $\delta_\varepsilon$ are shown to be most important for both the streamwise component and the cross-stream magnitude, accounting for $94.3\%$ and $91.9\%$, respectively. In addition, the deviatoric Hessian of $\delta_\varepsilon$ is also highly important for lift ($23.9\%$). It highlights how anisotropies in the surrounding particles influence lateral forces. Conversely, the filtered particle Reynolds number has limited importance. This is because the main Reynolds number dependence is mostly absorbed in the scaling factor, $F_{\mathrm{s}}$. The fluid velocity divergence has almost no importance ($\le 0.1\%$), in line with the incompressibility of the fluid. Surprisingly, fluid vorticity also contributes very little to the cross-stream magnitude, even though local flow rotation is physically linked to lift forces. \\
Overall, the ranked feature importance reveals that the trained neural network relies heavily on the geometrical features in its prediction rather than the flow field features. Consequently, if less information is contained in volume-fraction related features, the accuracy of the hydrodynamic force predictions is likely to deteriorate. This supports the theory explained in Section~\ref{sec:e3nn_results} that the hydrodynamic force predictions are less accurate for $\langle\varepsilon_{\mathrm{p}}\rangle < 0.1$ because the volume fraction data obtained with the filter width $\sigma/d_\mathrm{p}=0.5$ cannot describe the geometric properties of the particle assembly with sufficient accuracy. 

\begin{figure}
    \centering
    \includegraphics[width=\textwidth]{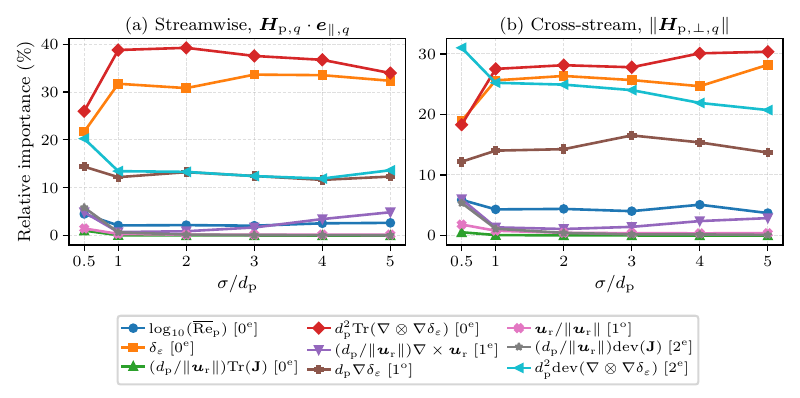}
    \caption{Relative feature importance (\%) obtained from expected integrated gradients of input features for Fold~0 as a function of the normalized filter width $\sigma/d_{\mathrm{p}}$: (a)~streamwise drag component $\boldsymbol{H}_{\mathrm{p},q} \cdot \boldsymbol{e}_{\parallel,q}$ and (b)~cross-stream lift magnitude $\|\boldsymbol{H}_{\mathrm{p},\perp,q}\|$.}
    \label{fig:e3nn_eig_sigma}
\end{figure}

Figure~\ref{fig:e3nn_eig_sigma} highlights the allocation of relative importance between filtered fluid velocity and volume-fraction-related features as a function of filter width $\sigma/d_{\mathrm{p}}$. At the narrowest filter width ($\sigma/d_{\mathrm{p}} = 0.5$), filtered velocity gradients remain relatively important (approximately $12\%$). This is because flow details can still be captured to some extent. However, for filter widths $\sigma/d_{\mathrm{p}} \ge 1$, filtered velocity gradients are widely removed by the filtering process and so become less important, accounting for $1\text{--}5\%$.

\section{Guidelines for using the trained neural network}
\label{sec:guidelines}
The trained neural network proposed in the present article can be used as a model for the hydrodynamic force in Euler-Lagrange simulations relying on the volume-filtering framework with a Gaussian filter. This section provides practical guidelines and details on how to compute the inputs needed to evaluate the neural network and how to interpret the outputs. Alongside the open-access repositories containing the volume-filtered PR-DNS data (\url{https://doi.org/10.5281/zenodo.24979590}) and the preprocessing and training code, trained weights, Open Neural Network Exchange (ONNX) models \citep{Bai2019}, and self-contained C++17 inference code (\url{https://doi.org/10.5281/zenodo.25188950}), these guidelines show how to implement and evaluate the neural network in most of the common solvers.

The inputs required to evaluate the trained neural network in a simulation can be divided into two categories, (\romannumeral 1) quantities derived from the volume-filtered fluid velocity, and (\romannumeral 2) quantities derived from the particle volume fraction deviation field. The volume-filtered velocity results from solving the volume-filtered NSE and is interpolated to the particle positions, where it is used to compute the relative filtered velocity (Eq.~\ref{eq:rel_vel_and_grad}) and the particle Reynolds number. Similarly, the volume-filtered velocity gradient and fluid volume fraction gradient from the flow solver are computed, interpolated to the particle positions, combined to form the relative filtered velocity gradient (Eq.~\ref{eq:rel_vel_and_grad}), and used as input for the neural network. The filter width input refers to the filter width associated with the volume-filtered velocity and is a simulation parameter. Guidelines on how to choose the filter width in simulations with the volume-filtering framework are provided in \citet{Hausmann2024a}.

The particle volume fraction deviation and its spatial derivatives are known analytically for a Gaussian filter and can be computed at any arbitrary filter width as long as the particle positions are known. As justified in Section~\ref{sec:data_extraction}, the proposed neural network takes these inputs at a filter width of $\sigma/d_\mathrm{p}=0.5$. For a given particle $m$, the expressions for $\delta_{\varepsilon,m}$, its gradient, and its Hessian are given in Eqs.~\eqref{eq:delta_epsilon}, \eqref{eq:vf_gradient}, and \eqref{eq:vf_hessian}, respectively. These expressions are sums over all neighboring particles, explicitly excluding the target particle itself ($q \neq m$). Omitting $q = m$ is essential because the self-contribution to the Hessian is a non-zero isotropic constant (Eq.~\ref{eq:vf_hessian_zerolimit}) that is excluded from the training data. In practice, the sum only needs to include the particles that lead to a significant contribution to the presently considered particle. The recommended distance between a particle and the presently considered particle to include its contribution is approximately $4\sigma$, which corresponds to $2d_\mathrm{p}$ with the chosen filter width. Therefore, the volume fraction deviation inputs are obtained by looping over all neighboring particles within $0 < \lVert\boldsymbol{x}_{\mathrm{p},m} - \boldsymbol{x}_{\mathrm{p},q}\rVert \le 2d_\mathrm{p}$ and evaluating Eqs.~\eqref{eq:delta_epsilon}, \eqref{eq:vf_gradient}, and \eqref{eq:vf_hessian}.

The resulting output of the model is the hydrodynamic force vector in the same arbitrary Cartesian coordinate system that the inputs are given in. Therefore, neither the inputs nor the outputs of the neural network require any rotation. It is worth noting that the predicted hydrodynamic force does not contain the buoyancy force. This force contribution must be added explicitly as $V_\mathrm{p}\rho_\mathrm{f}\boldsymbol{g}$, where $\boldsymbol{g}$ is the gravitational acceleration.

A common concern in Euler--Lagrange simulations, where the hydrodynamic force must be evaluated frequently, is that invoking the neural network may cause a significant computational overhead. The compiled C++17 ONNX Runtime API \citep[v1.32.0]{Onnx2021} was used to benchmark the inference time of the trained neural network on a single CPU thread (AMD Ryzen Threadripper 2920X, $3.5~\mathrm{GHz}$). In double precision (\texttt{float64}), processing one particle at a time ($\text{batch size} = 1$) takes $623~\mu\mathrm{s}$ per particle, whereas evaluating a batch of local particles ($\text{batch size} = 256$) reduces the per-particle inference time by $6.6\times$ to $94~\mu\mathrm{s}$. Converting the trained weights post-training to single precision (\texttt{float32}) further reduces the inference time to $547~\mu\mathrm{s}$ per particle ($\text{batch size} = 1$) and $66~\mu\mathrm{s}$ per particle ($\text{batch size} = 256$, $1.42\times$ faster than \texttt{float64}), while the resulting rounding error remains negligible.

\section{Conclusions}
\label{sec:conclusion}

We have constructed an $E(3)$-equivariant hydrodynamic force model for volume-filtered Euler--Lagrange point-particle frameworks. The training data are generated by explicitly volume-filtering particle-resolved direct numerical simulation (PR-DNS) fields of monodisperse sphere assemblies across a range of Reynolds numbers, solid volume fractions, and filter widths. 
The model predicts the drag and lift forces on each particle as functions of local volume-filtered quantities only, rather than as a sum of pairwise force contributions of the neighboring particles. The neighboring particles within a distance of approximately $2d_\mathrm{p}$ enter the model only through the local particle volume fraction deviation and its spatial derivatives, so that the number of model inputs is independent of the number of neighboring particles.

Specifically, it expresses the hydrodynamic force as $\boldsymbol{F}_{\mathrm{h}} = F_{\mathrm{s}} \cdot \boldsymbol{H}_{\mathrm{p}}$. A revised semi-empirical relationship is used to evaluate the frame-invariant scaling factor $F_{\mathrm{s}}$, which recovers the filtered Schiller--Naumann drag expression in the single-sphere limit for all filter widths. Further, a neural network with $E(3)$-equivariance is trained to relate volume-filtered flow and volume-fraction information, represented in their irreducible representations, to the dimensionless coefficient vector $\boldsymbol{H}_{\mathrm{p}}$. The analytical volume-fraction information is filtered using a width ($\sigma/d_{\mathrm{p}} = 0.5$) chosen to maximize local feature variance. Separating this from the filter width used for the flow field ($\sigma/d_{\mathrm{p}} \in [0.5, 5]$) ensures that local structural information is preserved despite coarse filtering of the velocity field.

When assessed \textit{a priori} on unseen test realizations, the model predicts particle-scale distributions of streamwise drag and cross-stream lift forces well in the moderate-to-dense regime. It maintains consistent accuracy across changes to the flow-solver filter width for $\sigma/d_{\mathrm{p}} \ge 1$, experiencing only a slight drop at the smallest filter width. Predictive accuracy also declines at high Reynolds numbers, where wake interactions become complicated and are only weakly represented in the input features. Similarly, performance degrades in dilute suspensions ($\langle \varepsilon_{\mathrm{p}} \rangle < 0.1$), where large inter-particle separations fall outside the narrow support of the $\sigma/d_{\mathrm{p}} = 0.5$ volume-fraction kernel. The model is also exactly $O(3)$ frame equivariant by construction, and the single-sphere data augmentation allows for an asymptotic transition to the isolated-sphere drag limit with no transverse forces.

Feature importance analysis based on Expected Integrated Gradients shows that the neural network primarily utilizes features derived from the particle volume fraction deviation and, to a lesser extent, flow-field gradients. As the dominant Reynolds-number dependence is encapsulated by the scaling factor $F_{\mathrm{s}}$, the neural network uses both the gradient and Hessian of $\delta_{\varepsilon}$ to deduce the effect of neighboring particles on streamwise and asymmetric transverse forces. Increasing the filter width progressively attenuates velocity-gradient information. However, the constant-scale volume-fraction features enable the model to retain its accuracy even with coarsely filtered flow fields.

To capture distant neighbor interactions in dilute suspensions where the inter-particle spacing exceeds the fixed ($\sigma/d_{\mathrm{p}} = 0.5$) kernel support, adding multi-scale volume-fraction information calculated using different filter widths could provide an effective method of describing both the local and non-local behavior within a system irrespective of volume fraction. Further work will also center on embedding the closure within fully coupled, time-evolving volume-filtered Euler--Lagrange methods. This will enable investigation of the closure's \textit{a posteriori} performance and computational cost in transient multiphase systems.

\begin{acknowledgments}
\textbf{Funding.}
The authors acknowledge the funding by the Deutsche Forschungsgemeinschaft (DFG, German Research Foundation) under project number 466092867 within the Priority Programme ``SPP 2331: Machine Learning in Chemical Engineering'' and the Deutsche Forschungsgemeinschaft (DFG, German Research Foundation) - Project-ID 422037413 - TRR 287. Bruno Blais acknowledges support by the Canada Research Chair (CRC-2022-00340) and the Natural Sciences and Engineering Research Council of Canada (RGPIN-2020-04510 Discovery Grant).

\textbf{Acknowledgements.}
The authors acknowledge the computing time granted on the HPC-cluster Sofja at OVGU Magdeburg.

\textbf{Declaration of interests.}
The authors report no conflict of interest.

\textbf{Data and software availability statement.}
The data supporting the findings of this study are openly available
in the repository \url{https://doi.org/10.5281/zenodo.24979590}. The code, trained network weights, compiled ONNX models, and inference examples used in this study are openly available in the repository \url{https://doi.org/10.5281/zenodo.25188950}.
\end{acknowledgments}

\appendix

\section{Gradient and Hessian of particle volume fraction deviation, $\delta_{\varepsilon}$}
\label{sec:vf_gradients}

Defining $\boldsymbol{r}_{\mathrm{p},q} = \boldsymbol{x}_{\mathrm{p},m} - \boldsymbol{x}_{\mathrm{p},q}$, as the relative position vector of the point of evaluation at the center of the $m$-th particle, $\boldsymbol{x}_{\mathrm{p},m}$, with respect to the $q$-th particle center, $\boldsymbol{x}_{\mathrm{p},q}$, the gradient of the particle volume fraction deviation is as follows:

\begin{equation}
\begin{aligned}
\left.\frac{\partial\delta_{\varepsilon,m}(\boldsymbol{x})}{\partial x_i} \right\rvert_{\boldsymbol{x} = \boldsymbol{x}_{\mathrm{p},m}} = \sum_{\substack{q=1 \\ q \neq m}}^{N_\mathrm{p}} \frac{-r_{\mathrm{p},q,i}}{\sqrt{2\pi}\sigma \lVert\boldsymbol{r}_{\mathrm{p},q}\rVert^3} \Biggl[ &\left( \frac{d_\mathrm{p} \lVert\boldsymbol{r}_{\mathrm{p},q}\rVert}{2} - \sigma^2 \right) \exp\left( -\frac{(2 \lVert\boldsymbol{r}_{\mathrm{p},q}\rVert - d_\mathrm{p})^2}{8\sigma^2} \right) \\
&+ \left( \frac{d_\mathrm{p} \lVert\boldsymbol{r}_{\mathrm{p},q}\rVert}{2} + \sigma^2 \right) \exp\left( -\frac{(2 \lVert\boldsymbol{r}_{\mathrm{p},q}\rVert + d_\mathrm{p})^2}{8\sigma^2} \right) \Biggr],
\end{aligned}
\label{eq:vf_gradient}
\end{equation}
and the Hessian of the particle volume fraction deviation is defined as:
\begin{equation}
\adjustbox{max width=0.9\linewidth}{$\displaystyle
\begin{aligned}
\left.\frac{\partial^2 \delta_{\varepsilon,m}(\boldsymbol{x})}{\partial x_i \partial x_j} \right\rvert_{\boldsymbol{x} = \boldsymbol{x}_{\mathrm{p},m}}  = \sum_{\substack{q=1 \\ q \neq m}}^{N_\mathrm{p}} \frac{-1}{\sqrt{2\pi}\sigma \lVert\boldsymbol{r}_{\mathrm{p},q}\rVert^3} \Biggl[ &\exp\left( -\frac{(2 \lVert\boldsymbol{r}_{\mathrm{p},q}\rVert - d_\mathrm{p})^2}{8\sigma^2} \right) \Biggl\{ \Biggl( \frac{d_{\mathrm{p}} \lVert\boldsymbol{r}_{\mathrm{p},q}\rVert}{2} -\sigma^2 \Biggr) \delta_{ij} 
\\
&+ \Biggl(1 + \frac{d^2_{\mathrm{p}}}{4\sigma^2} - \frac{d_{\mathrm{p}} \lVert\boldsymbol{r}_{\mathrm{p},q}\rVert}{2\sigma^2} + \frac{3\sigma^2}{\lVert\boldsymbol{r}_{\mathrm{p},q}\rVert^2} - \frac{3 d_{\mathrm{p}}}{2 \lVert\boldsymbol{r}_{\mathrm{p},q}\rVert} \Biggr) r_{\mathrm{p},q,i} r_{\mathrm{p},q,j} \Biggr\} 
\\
& + \exp\left( -\frac{(2 \lVert\boldsymbol{r}_{\mathrm{p},q}\rVert + d_\mathrm{p})^2}{8\sigma^2} \right) \Biggl\{ \Biggl( \frac{d_{\mathrm{p}} \lVert\boldsymbol{r}_{\mathrm{p},q}\rVert}{2} +\sigma^2 \Biggr) \delta_{ij} 
\\
&- \Biggl(1 + \frac{d^2_{\mathrm{p}}}{4\sigma^2} + \frac{d_{\mathrm{p}} \lVert\boldsymbol{r}_{\mathrm{p},q}\rVert}{2\sigma^2} + \frac{3\sigma^2}{\lVert\boldsymbol{r}_{\mathrm{p},q}\rVert^2} + \frac{3 d_{\mathrm{p}}}{2 \lVert\boldsymbol{r}_{\mathrm{p},q}\rVert} \Biggr) r_{\mathrm{p},q,i} r_{\mathrm{p},q,j} \Biggr\} \Biggr],
\end{aligned}
$}
\label{eq:vf_hessian}
\end{equation}
where $\delta_{ij}$ is the Kronecker delta. By radial symmetry, the excluded $q = m$ self-contribution has a vanishing gradient at $\boldsymbol{x} = \boldsymbol{x}_{\mathrm{p},m}$, so $\nabla\delta_{\varepsilon,m} = \nabla\varepsilon_{\mathrm{p}}$ there. Its Hessian, however, approaches the non-zero isotropic constant
\begin{equation}
\lim_{\boldsymbol{x}\to\boldsymbol{x}_{\mathrm{p},m}}
\frac{\partial^2\varepsilon_{\mathrm{p}}^{*}(\boldsymbol{x} - \boldsymbol{x}_{\mathrm{p},m})}{\partial x_i\,\partial x_j}
= -\frac{d_{\mathrm{p}}^3}{12\sqrt{2\pi}\,\sigma^5}
\exp\!\left(-\frac{d_{\mathrm{p}}^2}{8\sigma^2}\right)\delta_{ij}.
\label{eq:vf_hessian_zerolimit}
\end{equation}
\section{Mapping second-order tensors to their $O(3)$ irreducible representation}
\label{sec:mapping_irreps}

Let $\mathbf{T}$ be a general second-order Cartesian tensor whose components are arranged in row-major order:
\begin{equation}
    \mathbf{t} = \begin{bmatrix} 
    T_{xx} & T_{xy} & T_{xz} & T_{yx} & T_{yy} & T_{yz} & T_{zx} & T_{zy} & T_{zz} 
    \end{bmatrix}^\top \in \mathbb{R}^9.
\end{equation}
The projection into the $O(3)$ irreducible representation space $\mathcal{I} = 0^\mathrm{e} \oplus 1^\mathrm{e} \oplus 2^\mathrm{e}$ is governed by an orthonormal linear transformation:
\begin{equation}
    \mathbf{v} = \mathbf{C} \, \mathbf{t},
\end{equation}
where $\mathbf{v} \in \mathbb{R}^9$ is a concatenation of the components of the $3$ irreps as follows:
\begin{equation}
    \mathbf{v} = \begin{bmatrix}
    v_{0^\mathrm{e}}^{(0)} & 
    v_{1^\mathrm{e}}^{(-1)} & v_{1^\mathrm{e}}^{(0)} & v_{1^\mathrm{e}}^{(1)} & 
    v_{2^\mathrm{e}}^{(-2)} & v_{2^\mathrm{e}}^{(-1)} & v_{2^\mathrm{e}}^{(0)} & v_{2^\mathrm{e}}^{(1)} & v_{2^\mathrm{e}}^{(2)}
    \end{bmatrix}^\top.
\end{equation}
The change-of-basis matrix $\mathbf{C} \in \mathbb{R}^{9 \times 9}$ satisfies $\mathbf{C} \mathbf{C}^\top = \mathbf{I}_9$, ensuring strict preservation of the Frobenius norm ($\|\mathbf{v}\|_2 = \|\mathbf{T}\|_F$), and the mapping is given by:
\begin{equation}
\adjustbox{max width=0.88\linewidth}{$\displaystyle
\underbrace{
\begin{bmatrix}
\frac{1}{\sqrt{3}} & 0 & 0 & 0 & \frac{1}{\sqrt{3}} & 0 & 0 & 0 & \frac{1}{\sqrt{3}} \\[6pt]
0 & 0 & 0 & 0 & 0 & \frac{1}{\sqrt{2}} & 0 & -\frac{1}{\sqrt{2}} & 0 \\[6pt]
0 & 0 & -\frac{1}{\sqrt{2}} & 0 & 0 & 0 & \frac{1}{\sqrt{2}} & 0 & 0 \\[6pt]
0 & \frac{1}{\sqrt{2}} & 0 & -\frac{1}{\sqrt{2}} & 0 & 0 & 0 & 0 & 0 \\[6pt]
0 & 0 & \frac{1}{\sqrt{2}} & 0 & 0 & 0 & \frac{1}{\sqrt{2}} & 0 & 0 \\[6pt]
0 & \frac{1}{\sqrt{2}} & 0 & \frac{1}{\sqrt{2}} & 0 & 0 & 0 & 0 & 0 \\[6pt]
-\frac{1}{\sqrt{6}} & 0 & 0 & 0 & \frac{2}{\sqrt{6}} & 0 & 0 & 0 & -\frac{1}{\sqrt{6}} \\[6pt]
0 & 0 & 0 & 0 & 0 & \frac{1}{\sqrt{2}} & 0 & \frac{1}{\sqrt{2}} & 0 \\[6pt]
-\frac{1}{\sqrt{2}} & 0 & 0 & 0 & 0 & 0 & 0 & 0 & \frac{1}{\sqrt{2}}
\end{bmatrix}
}_{\mathbf{C} \in \mathbb{R}^{9 \times 9}}
\underbrace{
\begin{bmatrix}
T_{xx} \\[6pt]
T_{xy} \\[6pt]
T_{xz} \\[6pt]
T_{yx} \\[6pt]
T_{yy} \\[6pt]
T_{yz} \\[6pt]
T_{zx} \\[6pt]
T_{zy} \\[6pt]
T_{zz}
\end{bmatrix}
}_{\mathbf{t} \in \mathbb{R}^9}
=
\underbrace{
\left[
\begin{array}{c}
v_{0^\mathrm{e}}^{(0)} \\[6pt]
\begin{matrix}
v_{1^\mathrm{e}}^{(-1)} \\[3pt]
v_{1^\mathrm{e}}^{(0)} \\[3pt]
v_{1^\mathrm{e}}^{(1)}
\end{matrix} \\[6pt]
\begin{matrix}
v_{2^\mathrm{e}}^{(-2)} \\[3pt]
v_{2^\mathrm{e}}^{(-1)} \\[3pt]
v_{2^\mathrm{e}}^{(0)} \\[3pt]
v_{2^\mathrm{e}}^{(1)} \\[3pt]
v_{2^\mathrm{e}}^{(2)}
\end{matrix}
\end{array}
\right]
}_{\mathbf{v} \in \mathbb{R}^9}
\begin{array}{l}
\left. \vphantom{v_{0^\mathrm{e}}^{(0)}} \right\} \mathbf{0^\mathrm{e}} \; (\text{scalar invariant}) \\[6pt]
\left. \vphantom{\begin{matrix} v_{1^\mathrm{e}}^{(-1)} \\[3pt] v_{1^\mathrm{e}}^{(0)} \\[3pt] v_{1^\mathrm{e}}^{(1)} \end{matrix}} \right\} \mathbf{1^\mathrm{e}} \; (\text{axial pseudovector}) \\[6pt]
\left. \vphantom{\begin{matrix} v_{2^\mathrm{e}}^{(-2)} \\[3pt] v_{2^\mathrm{e}}^{(-1)} \\[3pt] v_{2^\mathrm{e}}^{(0)} \\[3pt] v_{2^\mathrm{e}}^{(1)} \\[3pt] v_{2^\mathrm{e}}^{(2)} \end{matrix}} \right\} \mathbf{2^\mathrm{e}} \; (\text{deviatoric tensor})
\end{array}
$}
\label{eq:cartesian_to_irreps}
\end{equation}
For a symmetric tensor, $\mathbf{T}$, the pseudovector components in $\mathbf{v}$ are dropped, and the matrix $\mathbf{C}$ reduces to  $\mathbf{C}^\mathrm{sym} \in \mathbb{R}^{6 \times 9}$.

\bibliographystyle{jfmc}

\end{document}